\documentclass{aa}  

\usepackage{graphicx}
\usepackage{natbib}
\usepackage{txfonts}
\usepackage[utf8]{inputenc}
\usepackage{lipsum}
\usepackage{newunicodechar}
\newunicodechar{，}{,}
\usepackage{subcaption}         
                                
\usepackage{lscape}             
\usepackage{placeins}

\begin{document}

   \title{The potential of the He~\textsc{I} D3 5876~\AA\ line for diagnosing chromospheric flares}

   \titlerunning{The potential of the He~\textsc{I} D3 5876~\AA\ line for diagnosing chromospheric flares}
   \authorrunning{Ya Wang et al.}
  
   \author{Ya Wang\inst{1}, Christopher Osborne\inst{2}, Jianping Li\inst{1}, Jorrit Leenaarts\inst{3}, Haisheng Ji\inst{1}, \\ Lyndsay Fletcher\inst{2,4},
        \and Jaime de la Cruz Rodr\'iguez\inst{3}
        }

   \institute{Key Laboratory of Dark Matter and Space Astronomy, Purple Mountain Observatory, CAS, Nanjing, 210023, China\\
             \email{wangya@pmo.ac.cn}
             \and SUPA School of Physics \& Astronomy, University of Glasgow, Glasgow, G12 8QQ, UK
             \and Department of Astronomy, Stockholm University, Alba Nova University Center, Stockholm, SE-106 91, Sweden
             \and Rosseland Centre for Solar Physics, University of Oslo, P.O.Box 1029 Blindern, No-0315 Oslo, Norway\\ }

   \date{Received Nov. 27, 2026}

  \abstract
   {Helium~\textsc{i} D3 5876~{\AA} is a chromospheric line that generally appears in weak absorption on the solar disk, making chromospheric structures difficult to discern in the quiet Sun and during weak solar activity. Here, we present the first detailed flare radiation-hydrodynamic (RHD)-based, non-equilibrium non-local thermodynamic equilibrium (NLTE) forward modelling of He~\textsc{i} D3, and confront the synthetic profiles with high-resolution solar flare observations. }
   {We aim to study the properties and formation of He~\textsc{i} D3 5876~{\AA} line in a C3.6 flare.} 
   {We perform non-LTE calculations under non-equilibrium conditions by implementing the ``NE-NLTE'' method, whereby ionization is fixed to known non-equilibrium fractions from RADYN. We adopt the 1F11E20D4 flare model from the F-CHROMA RADYN simulations, which is heated by an electron beam, and 
   compare the resulting synthetic He~\textsc{i} D3 5876~{\AA} line profiles with high-resolution spectral scans obtained with the Swedish 1 m Solar Telescope (SST). }
  {The synthetic He~\textsc{i} D3 5876~{\AA} profiles qualitatively reproduce the observed spectral evolution during the emission phase of the flare. The model also predicts a short-lived negative-flare phase before the transition to emission, with a contrast of 10$-$49\%, although this phase is not detected in the present observations. The contribution-function analysis further shows that, for the flare atmosphere considered here, the emergent D3 radiation predominantly originates from plasma with temperatures of approximately 2.5$-$3.5$\times10^4$ K. In addition, the temporal evolution of the synthetic profiles is influenced not only by Doppler shift but also by variations in the source function.}
  {The RHD-based non-equiliubrium NLTE calculations demonstrate the diagnostic potential of the He~\textsc{i} D3 5876~{\AA} line for probing the flaring chromosphere. The predicted negative-flare phase provides a testable model prediction for future high-cadence observations. The results also demonstrate that the Lightweaver radiative-transfer framework using the ``NE-NLTE'' method, when it incorporates the non-equilibrium ionization information from RADYN, provides an efficient approach for synthesizing helium-triplet lines under flare conditions.}


   \maketitle
   \nolinenumbers

\section{Introduction}
Solar flares are a remarkable phenomenon in the solar atmosphere and are generally believed to be the result of the sudden release of magnetic energy stored in the solar corona. The total energy released in strong flares typically ranges from $10^{31}$ to $10^{32}$ erg \citep{Priest2002}. 
During a flare, magnetic free energy is converted into nonthermal particle acceleration, plasma heating, bulk plasma motions, radiation and waves. It emits energy across the wide electromagnetic spectrum, from radio to X-ray and $\gamma$-ray \citep[e.g.,][]{Fletcher2011}. The most commom assumption is that a substantial fraction of the energy released is carried by nonthermal electrons. These accelerated particles propagate downward along newly reconnected magnetic field and interact with the dense and cool plasma in the lower atmosphere via Coulomb collisions. This process produces hard X-ray emission and heats the chromosphere \citep{Krucker2003}. The energy deposition of these accelerated electrons in the chromosphere leads to the formation of flare ribbons observed in chromospheric spectral lines, such as the H$\alpha$ line and Ca~\textsc{ii} H \& K lines. The heating also drives gentle or explosive chromospheric evaporation, filling flare loops with hot plasma that subsequently produces soft X-ray and extreme ultraviolet radiations \citep{1978ApJ...220.1137A}.\\

With the advancement of both ground- and space-based solar telescopes, high-resolution observations have revealed fine structures within flare ribbons, particularly during the early phase of solar flares. These observations show that flare ribbons often exhibit a narrow leading edge \citep{2016ApJ...819...89X, 2024ApJ...970...21K}, which can appear as a dark ribbon front in He~\textsc{i} 10830~{\AA} observations \citep{2016ApJ...819...89X, 2021ApJ...912..153K}. Such darkening phenomena are closely related to the concept of ``negative flares'', originally identified in stellar continuum observations. Extending this idea to the Sun, \citet{Henoux1990} introduced the concept of ``black-light flares'' (BLFs), proposing that the observed intensity reduction is caused by enhanced H$^-$ opacity resulting from nonthermal ionization of hydrogen driven by electron beam bombardment in the lower atmosphere. In addition, helium triplet transitions are also sensitive to nonthermal processes. \citet{2005A&A...432..699D} demonstrated, through non-LTE calculations, that collisional ionization followed by recombination may contribute to populating the helium triplet levels, thereby affecting the formation of the He~\textsc{i} 10830~{\AA} line. 
Subsequent high-resolution observations confirmed that flare ribbon fronts indeed exhibit dimming in this line \citep{2016ApJ...819...89X}. Further detailed analyses by \citet{2020ApJ...897L...6H} and \citet{2021ApJ...912..153K} established that nonthermal collisional ionization plays a key role in producing the darkening observed at flare onset. More recent studies by \citet{2023ApJ...944..104P} and \citet{2024ApJ...970...21K} reproduced consistent long-lived ribbon fronts with realistic darkenings when the chromosphere is gently preheated by a sustained small flux of nonthermal electrons. These studies highlight that the He~\textsc{i} 10830~{\AA} line serves as a powerful diagnostic tool for probing nonthermal energy transport processes in solar flares.\\

The He~\textsc{i} D3 5876~{\AA} line shares similar atomic properties with the He~\textsc{i} 10830~{\AA} line. According to the helium term diagram, both lines originate from transitions within the helium triplet system and share the state level 1s2p $^3{P}_{2,1,0}$. Solar observation in the He~\textsc{i} D3 5876~{\AA} line date back to the 1970s and 1980s. However, this line is optically thin and displays very weak absorption on the solar disk, even weaker than the He~\textsc{i} 10830~{\AA} line, which makes on-disk observations challenging. As a result, the application of the He~\textsc{i} D3 5876~{\AA} line in on-disk solar studies has been relatively limited. He~\textsc{i} D3 5876~{\AA} has been considered a ``gold mine'' for determining the conditions in solar flares by \citet{1988assu.book.....Z}. 
Observationally, the line often appears in absorption in weak flares, and presents emission in energetic events. Similar to the He~\textsc{i} 10830~{\AA} line, the He~\textsc{i} D3 5876~{\AA} line can also be used to study ``negative flares'' on the Sun or Sunlike stars \citep[e.g.,][]{2016ApJ...819...89X,2013ApJ...774...60L}. In some cases, compact and transient bright cores observed in He~\textsc{i} D3 5876~{\AA} line are spatially and temporally associated with white-light flare emission and hard X-ray sources \citep{1983ApJ...271..832F}. These characteristics suggest that the He~\textsc{i} D3 5876~{\AA} line can serve as an important diagnostic of flare energy deposition and evolution when combined with continuum and hard X-ray observations. In a recent study, \citet[][]{2026A&A...708A..57V} reports the first unambiguous detection of linear polarization in He~\textsc{i} D3 during a flare, together with the temporal evolution of the He~\textsc{i} D3 intensity profile and absorption, for an M7 event. In addition, the He~\textsc{i} D3 5876~{\AA} line is also valuable for tracing stellar activity in late-type stars \citep{1984PASP...96..231W}.\\

The main purpose of this work is to investigate the information and diagnostic capability of the He~\textsc{i} D3 5876~{\AA} line during solar flares. In particular, this study aims to address two key questions. First, we examine how well radiative hydrodynamic flare simulations reproduce the observed properties of the He~\textsc{i} D3 5876~{\AA} line, thereby providing a critical test of the predictive capability of RADYN flare models. Second, we evaluate the diagnostic potential of the He~\textsc{i} D3 5876~{\AA} line for solar flare studies, exploring the physical information about flare energy deposition, chromospheric heating, and nonthermal electron beams inferred from its spectral behaviour. \\

To address these questions, we study a C3.6 class solar flare that occurred on May 5th, 2015 (SOL2015-05-15T11:02:33\footnote{ \url{https://www.lmsal.com/hek/her?cmd=view-voevent&ivorn=ivo://helio-informatics.org/MVN_EUV_20150515-110233}}) and was observed by the Swedish 1 m Solar Telescope \citep[SST,][]{2008ApJ...689L..69S}. This event has previously been analysed by \citet{2019A&A...621A..35L}. The SST/CRISP observation shows both emission and absorption signatures in the He~\textsc{i} D3 5876~{\AA} line during the flare, together with full Stokes measurements. Using the Hazel inversion code \citep{2008ApJ...683..542A}, the vector magnetic field in the filament was obtained by \citet{2019A&A...621A..35L}. Here, we revisit this observation and perform modelling using RADYN and Lightweaver codes to determine the physical processes responsible for the absorption and emission features of the He~\textsc{i} D3 5876~{\AA} line and state its usefulness as a diagnostic of flare energy transport in the solar chromosphere. The observation and modelling are described in Sections 2 and 3, respectively. Results are presented in Section 4. Discussion and conclusions are in Section 5. \\

\section{Observation}
\subsection{SST/CRISP observation and data reduction}
The observational data were obtained with the Swedish 1-m Solar Telescope (SST) at La Palma using the CRisp Imaging SpectroPolarimeter \citep[CRISP;][]{2008ApJ...689L..69S, 2026A&A...705A..55S}. The dataset was processed using the SSTRED reduction pipeline \citep[][]{2015A&A...573A..40D, 2021A&A...653A..68L}. Atmospheric seeing effects were compensated using the multi-objet-multi-frame-blind-deconvolution technique \citep[MOMFBD;][]{2005SoPh..228..191V, 2002SPIE.4792..146L}. A field-of-view dependent polarimetric calibration was performed following \citet{2008A&A...489..429V} and \citet{2011A&A...534A..45S}. The scan wavelengths consist of 16 wavelength positions in the He~\textsc{i} D3 5876~{\AA} line. The wavelength positions are $\lambda$=[-0.660, -0.462, -0.264, -0.198, -0.132, -0.066, 0, 0.066, 0.132, 0.198, 0.264, 0.363, 0.495, 0.693, 0.891, 1.254]~{\AA} with an interval of 0.066~{\AA}. The SST observations cover the time interval from 11:57 UT to 12:01 UT on May 5th, 2015.\\

\subsection{Overview of the flare event}
The target event is a C3.6 class flare (Figure 1) that occurred in NOAA active region AR 12335 (S15 E10\footnote{ \url{https://www.solarmonitor.org/index.php?date=20150505&region=12335}}). The field of view (FOV) of the SST is targeted at the western part of the active region. In the He~\textsc{i} D3 5876~{\AA} images obtained with SST/CRISP (Figure 1a), both absorption and emission features are observed. Due to the optically thin property of the line, the photospheric background, including sunspots and granulation, remains clearly visible. The photospheric continuum intensity (Figure 1b) and the magnetograms (Figure 1c) from the HMI.Ic$_{-}$45s and HMI.B$_{-}$45s data series, provided by the Helioseismic and Magnetic Imager \citep[HMI;][]{2012SoPh..275..229S} onboard the Solar Dynamics Observatory \citep[SDO;][]{2012SoPh..275....3P}, were used to characterize the magnetic configuration of the region. The active region consists of scattered sunspots and pores and exhibits a $\beta\gamma$ magnetic configuration. Several small pores and scattered penumbrae are located in the western part of the region, forming a bipolar magnetic structure where the flare occurred. The polarity inversion line (PIL), indicated by red curves, lies along these pores and is derived from the HMI magnetogram. \\

\begin{figure*}
  \resizebox{12cm}{!}{\includegraphics{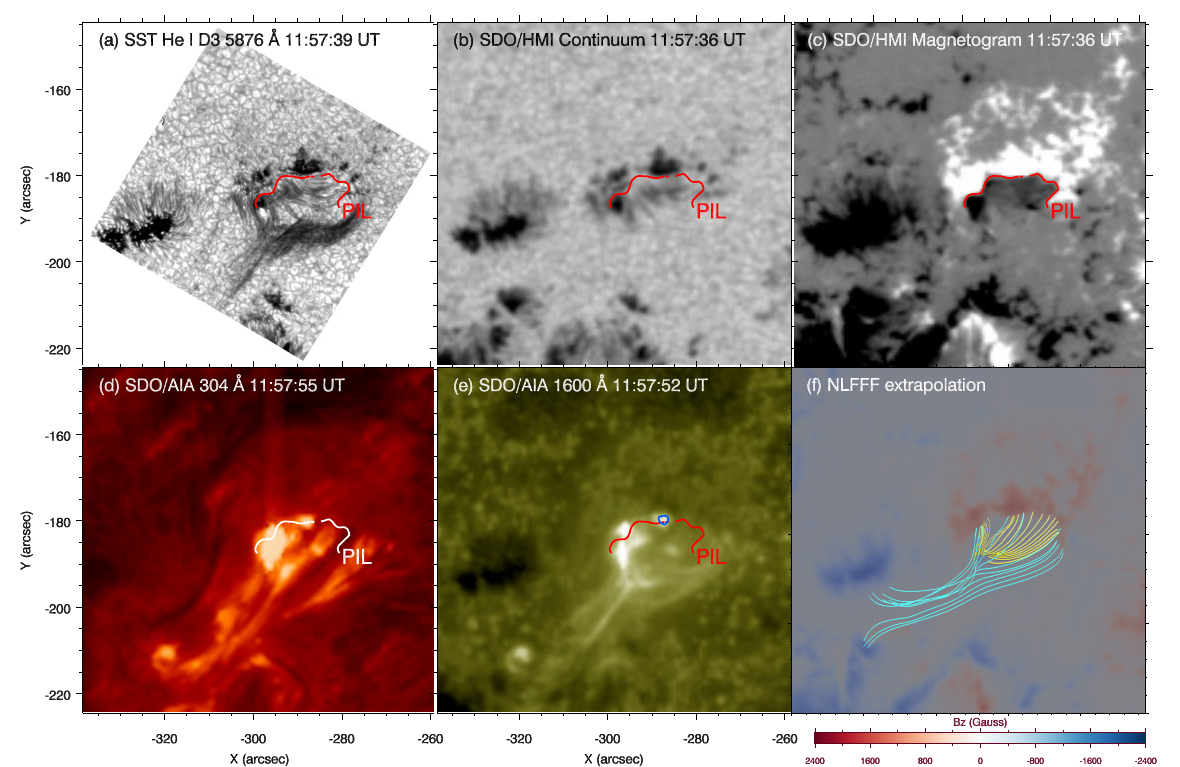}}
  \hfill
  \parbox[b]{55mm}{
      \caption{Panels (a)$-$(b) \& (d)-(e): near-simultaneous images of the sunspot and the flare emission are shown at multiple wavelengths He~\textsc{i} D3 5876~{\AA} from SST/CRISP, continuum from SDO/HMI, 304 and 1600~{\AA} from SDO/AIA. Panel (c): The corresponding magnetogram along the line of sight from SDO/HMI. Panel (f): The magnetic topology of a fan-spine structure obtained from the NLFFF extrapolation seen from the Z-direction. The background shows the bottom boundary, which represents the magnetic field component Bz. The cyan and yellow lines indicate the extrapolated magnetic field lines. The red (panels a-c and e)/white (panel d) curves depict the PIL of the magnetic field. The blue circle depicted in the 1600~{\AA} image (panel e) represents the brightening area, which is used in the calculation of the peak energy flux. The intensity threshold of the blue contour is 1600 DN$s^{-1}$.}
      \label{figure1}
  }
\end{figure*}

To investigate the multi-thermal response of the flare, we analysed observations from the Atmospheric Imaging Assembly \citep[AIA;][]{2012SoPh..275...17L} onboard SDO. SDO/AIA takes spatially resolved full-disk images (4096 $\times$ 4096 pixels) in seven EUV passbands and two UV passbands with a spatial resolution of 1.2$\arcsec$ (pixel size of 0.6$\arcsec$) and cadences of 12 s and 24 s, respectively. Near-simultaneous UV and EUV images at 11:57 UT are shown in Figure 1. The 304~{\AA} passband image is dominated by He~\textsc{ii} emission ($\log T$\,[K] $\sim$4.7) and is sensitive to the upper chromosphere and transition region. The  1600 \AA\ passband contains emission mainly from C~\textsc{iv} ($\log T$\,[K]=5.0) and the Si continuum. The 304~{\AA} images reveal materials ejections and the flare kernel (Figure 1d), while the 1600 \AA\ image (Figure 1e) shows the flare footpoints forming a semicircular or circular ribbon.\\

The flare brightening observed in the SDO/AIA 1600~{\AA} passband is located along the PIL and spatially corresponds to the footpoints of the magnetic field lines in the coronal magnetic topology (Figure 1f) derived from non-linear force-free field (NLFFF) extrapolation. The NLFFF extrapolation was performed using the optimization method of \cite{2004SoPh..219...87W} and \cite{2006SoPh..233..215W}. The vector magnetic field from the hmi.B$_{-}$720s data series at 11:00:00 UT was used as the bottom boundary in the NLFFF extrapolation. The computational domain has dimensions of 253$\times$174$\times$253 Mm$^{3}$. The extrapolated magnetic topology reveals a dome-like structure consisting of a fan-spine configuration. The magnetogram used for the NLFFF extrapolation was obtained at 11:00 UT, approximately one hour before the C3.6 flare studied here. An additional C6.6 flare occurred at around 11:28 UT, indicating that the magnetic configuration may have evolved during the interval preceding the studied event. Thus, the extrapolated field may not fully represent the magnetic configuration at the flare onset. However, an NLFFF extrapolation using a later magnetegram (11:48 UT) shows a similar large-scale dome-shaped topology. We therefore use the 11:00 UT extrapolation to illustrate the overall magnetic environment of the event and to show the footpoints of the magnetic lines, while acknowledging the uncertainty in the detailed magnetic configuration at the time of the flare. The SST/CRISP He~\textsc{i} D3 5876~{\AA} observation images show that the C-class flare is accompanied by materials ejections located beneath this dome structure, consistent with the cartoon described by \citet{2019A&A...621A..35L}. \\

\subsection{Flare timing and high-energy emission}

The SST observations span the time interval from 11:57 to 12:01 UT, which is indicated by the vertical dashed lines in Figure 2. Figure 2 displays the lightcurves from the Fermi Gamma-ray Space Telescope (panel a) and Geostationary Operational Environment Satellite (GOES-15; panel b) for the period from 11:00 to 13:00 UT on May 5th, 2015. The GOES X-ray fluxes in the 1$-$8 and 0.5$-$4 \AA\ channels are shown in panel (b) of Figure 2. It captures a C6.6 class flare at about 11:28 UT, which is not detected in Fermi data. The time derivative of GOES flux is also shown in Figure 2c. Hard X-ray (HXR) observations were obtained from the Gamma-ray Burst Monitor \citep[GBM;][]{2009ApJ...702..791M} onboard Fermi, which provides HXR data in the energy range from 8 keV to 40 MeV. We selected the data from detector N4 to derive the parameters of the nonthermal electron beam, assuming a thick-target model. The time profiles in the 4.5$-$15.0 and 15.0$-$25.0 keV energy ranges show two peaks at approximately 11:47 and 11:58 UT. These peaks at 4.5$-$25 keV coincide with the two peaks in the time derivative of the GOES 1$-$8~{\AA} flux, consistent with the Neupert effect \citep{1968ApJ...153L..59N}. The GOES and Fermi data were obtained through the SolarSoft (SSW) database \citep{Freeland1998SoPh..182..497F}. \\

\begin{figure}[ht!]
    \centering
    \includegraphics[width=\columnwidth]{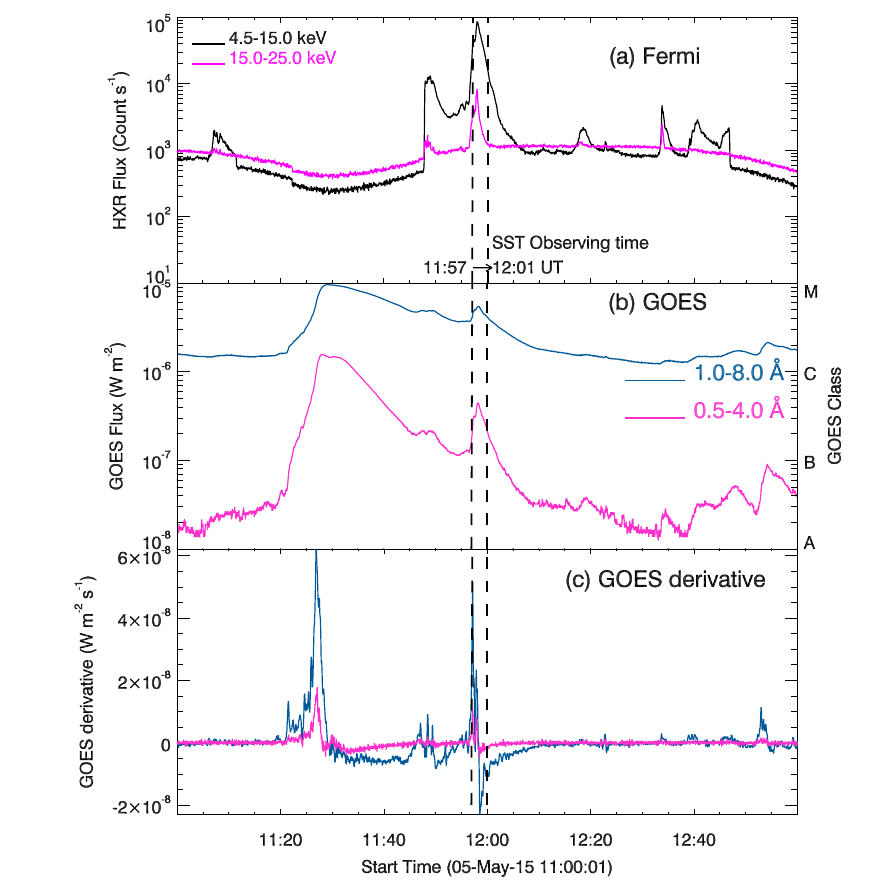}
    \caption{Panel (a): The X-ray fluxes from Fermi in two energy ranges from 4.5 to 25 keV for the C3.6 class flare on 2015 May 5. Panel (b): The SXR fluxes observed by GOES in 1.0$-$8.0 (blue) and 0.5$-$4.0 \AA\ (purple) passbands for C6.6 and C3.6 flares. Panel (c): The time derivative of the SXR 1.0$-$8.0 \AA\ and 0.5$-$4.0 \AA\ fluxes. The two vertical dashed lines indicate the observing time of SST for the C3.6 flare from 11:57 to 12:01 UT.}
    \label{figure2}
\end{figure}

The parameters of the electron beam are used to investigate the response and formation of the He~\textsc{i} D3 5876~{\AA} line during the C3.6 class flare using the ``non-equilibrium non-LTE (NE-NLTE)'' calculation, which is described in detail in the next section. We first performed Fermi hard X-ray spectral fitting using a thermal component (blue) plus a nonthermal component (red) for the time interval from 11:57:23 to 11:57:40 UT, as shown in Figure 3. The nonthermal electron energy flux was calculated using the ``calc$_{-}$nontherm$_{-}$electron$_{-}$energy$_{-}$flux" routine in the SSW/IDL package. The input parameters of the routine include the total integrated electron flux, the low delta, the break energy, the high delta, the low/high energy cutoff, and reference energy obtained from the Fermi spectral fitting.
The flare brightening area was estimated from the SDO/AIA 1600~{\AA} image. We approximated the brightening region as a circular area (Figure 1e), indicated by the blue circle, at the flare loop footpoint during the energy release process. \\

\begin{figure}[ht!]
\includegraphics[width=\columnwidth]{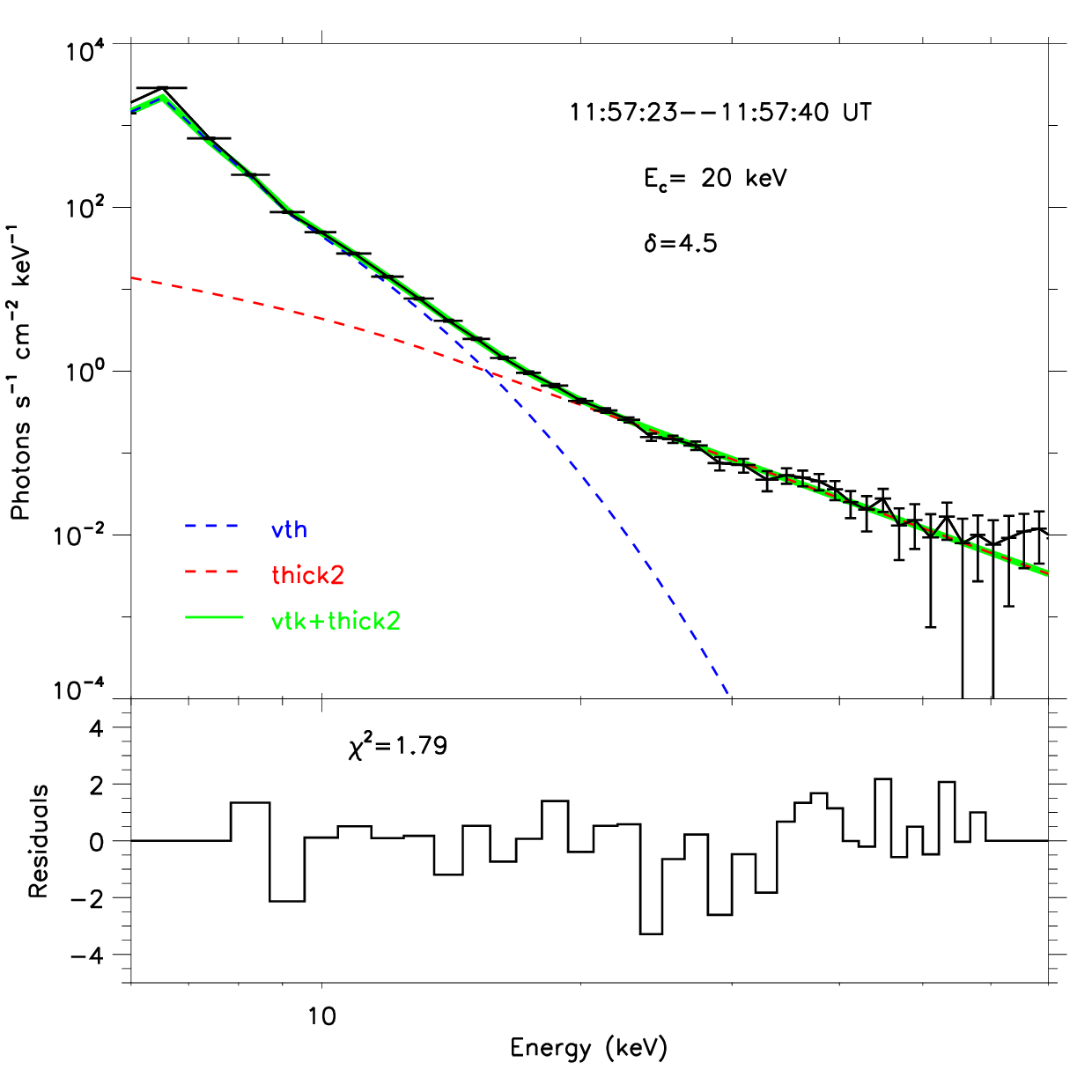}
\caption{The X-ray spectrum with error bars in the energy range of 4$-$70 keV. The fitted thermal (blue) and nonthermal (red) components and their sum (green) in the time range of 11:57:23 and 11:57:40 UT are shown. The fitting parameters, including low-energy cutoff ($E_{c}$) and spectral index ($\delta$) for the nonthermal component, are labelled in the panels.}
\label{figure3}
\end{figure}

We selected the region enclosed by the blue circle as the flare-loop footpoint. First, the NLFFF extrapolation indicates that this region is located along the PIL and lies between the footpoints of the fan-shaped magnetic structure identified by the extrapolated magnetic field lines. The spatial correspondence suggests that the selected region is closely related to the magnetic configuration involved in the flare. Second, the flare excess emission observed in 1600~{\AA} passband originates primarily from the lower solar atmosphere and is dominated by chromospheric and transition region emission formed over the temperature range (4.2 < $\log T$, $\mathrm{K}$ < 5.1; \citet{2019ApJ...870..114S}). Enhanced emission in this passband is therefore widely used as a proxy for flare footpoint heating. The blue contour corresponds to an intensity threshold of 1600 DN$s^{-1}$ and the enclosed area is identified as the flare footpoint brightening region. Alternative selection criteria have been adopted in previous studies \citep{2016ApJ...827...38R,2023ApJ...952L...6S}. In addition, the selected region is relatively isolated from nearby brightenings, minimizing contamination from adjacent flare kernels. This is particularly important for comparison with RADYN simulations, which model energy transport and radiative response along a single one-dimensional magnetic flux tube extending from the sub-photosphere into the corona. \\

And then, the peak energy flux was obtained by dividing the nonthermal electron energy flux by the brightening area. The total energy flux is taken to be 10 times the peak energy flux when the heating duration is 20 s. The resulting parameters are low energy cutoff of 20 keV, a spectral index of 4.5, and a total energy flux of 1.0$\times$10$^{11}$ erg cm$^{-2}$.\\

\section{Modelling}
\label{sec:style}
\subsection{F-CHROMA RADYN simulation} \label{sec:style}
The radiation hydrodynamics (RHD) code, RADYN, solves the plane-parallel, coupled, nonlocal, nonlinear equations of hydrodynamics, radiation transfer, and atomic-level populations along a 1D flux tube, extending from the sub-photosphere to the corona. RADYN was originally written by \citet[]{1992ApJ...397L..59C,1995ApJ...440L..29C,1997ApJ...481..500C} to study the formation of solar Ca~\textsc{ii} H \& K bright grains \citep{1997ApJ...481..500C} and acoustic shocks in the chromosphere \citep[using the adaptive grid of][]{1987JCoPh..69..175D}. It was developed further by \citet[][]{1999ApJ...521..906A} and \citet[][]{2005ApJ...630..573A,2015ApJ...809..104A} to include soft X-ray, extreme ultraviolet, and ultraviolet (XEUV) radiation and electron beam heating. For a detailed description of the code and method, one can refer to the above-mentioned papers. \\

The RADYN output used in this study is available from the F-CHROMA database \footnote{ \url{https://star.pst.qub.ac.uk/wiki/public/solarmodels/start.html}}\citep{2023A&A...673A.150C}. In the F-CHROMA grid of models, the RADYN code includes three elements: a hydrogen atom with five bound levels and the continuum, a helium atom with nine levels spread over He\,\textsc{i}$-$\textsc{iii}, the Ca~\textsc{ii} ion with five bound levels and the continuum. RADYN solves the above equations for these atomic species. \\ 

The starting atmosphere model is VAL-C \citep{1981ApJS...45..635V} for the simulations provided, and the atmosphere is heated by a non-thermal electron beam. Based on the derived electron parameters we use ``radyn$_{-}$out.val3c$_{-}$d4$_{-}$1.0e11$_{-}$t20s$_{-}$20kev$_{-}$fp" from the publicly available grid of RADYN models provided by the European Commission-funded F-CHROMA collaboration corresponding to a non-thermal electron beam with a spectral index of 4, a low-energy cutoff of 20 keV and a total energy of 1.0$\times$10$^{11}$ erg cm$^{-2}$. We write it as the 1F11E20D4 model for short throughout this paper. The energy flux is injected at the apex of the loop in the corona and then propagates downwards along one-half of the symmetric flux loop, which extends from the subphotosphere through the corona. It has a half-length of 10 Mm. The electron beam heating lasts for 20 s and follows a triangular profile in time, reaching a maximum at 10 s. The energetic electron transport is solved using the Fokker-Planck equation. The simulation runs for 50 s, and results are given at a cadence of 0.1 s. The RADYN code calculates time-evolving atmospheric parameters from the photosphere to the corona and emission in some chromospheric spectral lines and continua. \\

The resulting atmospheric stratification, including temperature, macroscopic velocity, and electron density, is shown in Figure 4. The atmospheric temperature (panel b) responds sensitively to the electron beam heating. The beam heating rate (panel a) peaks at heights of approximately 1.2$-$1.3 Mm, with energy deposition occurring over the range 1.1 to 1.6 Mm. As a consequence, the temperature increases, and the top of the chromosphere and the transition region expand to higher altitudes as the heating proceeds. The expansion is the evaporation with upward velocities ranging from a few km s$^{-1}$ to about 70 km s$^{-1}$ below 2 Mm (panel d). The heating of the chromosphere also enhances excitation and ionization of helium atoms from the $^{3}S$ level, resulting in an increase in electron density (panel c). Around the time of peak heating ($\sim$ 10 s), the macroscopic velocity exhibits a downflow of about 1$-$5 km s$^{-1}$, which propagates towards deeper layers with decreasing speed, as shown in panel (d).\\

\begin{figure*}
  \resizebox{12cm}{!}{\includegraphics{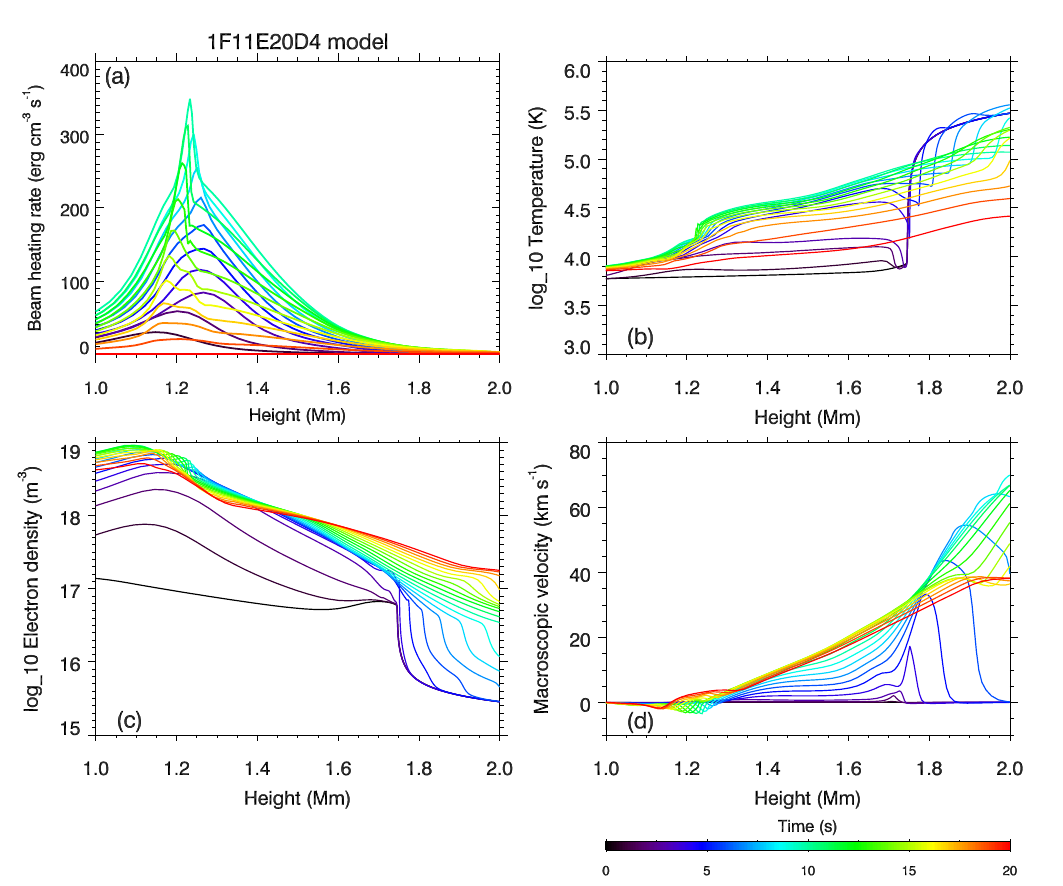}}
  \hfill
  \parbox[b]{55mm}{
  \caption{The electron beam heating rate (panel a) and atmospheric variables (panels b$-$d) for the 1F11E20D4 simulation, with the VAL-C atmospheric model plotted in black. The evolution of the beam heating rate and the atmosphere (including temperature (panel b), electron density (panel c), and velocity (panel d) is represented by different colours. Positive (negative) velocities correspond to upflows (downflows). Quantities are plotted at 1.0 s intervals.}
  \label{figure4}
}
\end{figure*}

\subsection{Post-processed radiative transfer using Lightweaver} \label{sec:style}
The Lightweaver radiative transfer (RT) framework\footnote{ \url{https://github.com/Goobley/Lightweaver}}, written by \citet{2021ApJ...917...14O}, is a Python package wrapping a C++ core for numerical non-LTE (NLTE) radiative transfer. The goal of Lightweaver is to provide a more flexible tool for plane-parallel radiative transfer. Solving the radiative transfer problem consists of two coupled subproblems: obtaining the specific intensity by solving the radiative transfer equation and updating the populations based on the radiative rates obtained from the formal solution, which are solved iteratively. The numerical techniques implemented in Lightweaver follow the approaches of \citet{2001ApJ...557..389U} and the RH code\footnote{ \url{https://github.com/han-uitenbroek/RH}}. The full-preconditioning Multilevel Accelerated Lambda Iteration (MALI) approach of \citet{1992A&A...262..209R} is used, allowing for overlapping transitions. In addition, Lightweaver implements the iterative PRD approach developed for RH \citep{2001ApJ...557..389U}. In case with stronger flow, the hybrid angle approximation scheme from \citet{2012A&A...543A.109L} was used in Lightweaver. \\

The RADYN outputs are prepared for input to Lightweaver. This is done by decomposing the time-resolved atmospheric arrays into multiple atmospheric ``snapshots". These snapshots define the temperature, electron density, macroscopic velocity, and microturbulent velocity (2 km $s^{-1}$). Each of the helium lines is treated with complete redistribution (CRD) effects. Under the assumption of CRD, the frequency of any absorbed photon is uncorrelated with the frequency of the emitted photon due to collisions that occur during the lifetime of the excited state, i.e. the line emission and absorption profiles are equal. The He~\textsc{i} D3 5876~{\AA} line is usually formed in a thin layer in the upper chromosphere with modest opacities. Therefore, this line can be calculated under the assumption of CRD.\\

In Lightweaver, elements are classified into three categories. They are (1) background species: bound-free transitions are considered under the assumption of LTE. (2) Detailed species: all transitions are considered in detail, using either a previous NLTE simulation or LTE populations, and (3) active species: all transitions are considered in detail, and iterating populations. For the collisional rates, which are the same as the RH code, different formulations for collisional rates are available in Lightweaver, including tabulated collision strength, tabulated collisional ionization, and excitation rates of neutrals by electrons, etc. More details on Lightweaver are available in \citet{2021ApJ...917...14O}.\\

\subsection{Method} \label{subsec:method}

Lightweaver treats atmospheric snapshots independently without considering temporal evolution, i.e. the level populations and radiative transfer equation are resolved for each snapshot. 
For our study of He~\textsc{i} D3 5876~{\AA}, we employ the 27-level helium model atom from the RH code. \\

We adopted the 27-level helium atomic model He$_{-}$10830$_{-}$d3.atom from the RH atomic database. The model consists of 20 He~\textsc{i} levels, 6 He~\textsc{ii} levels, and the ground state of He~\textsc{iii}. The fine structure of the ($^{3}P_{2,1,0}$) and ($^{3}D_{3,2,1}$) terms involved in the He~\textsc{i} D3 multiplet is explicitly resolved, allowing the six D3 fine-structure components to be treated individually. The atomic model includes bound-bound radiative transitions, photoionization continua, collisional excitation, and collisional ionization. Electron-impact collisional coupling between the fine-structure (J) levels of the ($^{3}P_{2,1,0}$) and ($^{3}D_{3,2,1}$) terms is also included. Electron-impact excitation rates for allowed transitions are estimated using van Regemorter formula. The background atomic species consist of C, O, Si, Al, Ca, Fe, Mg, N, Na, and S, which are treated in LTE, while hydrogen is treated using the time-dependent non-LTE populations obtained from RADYN.\\

\citet{2014ApJ...784...30G} studied the populations of the triplet levels under non-equilibrium ionization and statistical equilibrium during a shock using 1D modelling and found that the triplet levels are significantly more populated when considering non-equilibrium ionization. When non-equilibrium ionization is considered, the kinetic equilibrium equation 

\begin{equation}
    \frac{\partial n_i}{\partial t} + \frac{\partial n_i v}{\partial z} - \left( \sum_{j \ne i}^{N'} n_j P_{j,i} - n_i \sum_{j \ne i}^{N'} P_{i,j} \right) = 0,
    \label{eq:placeholder}
\end{equation}
is solved, where $P_{i,j}=C_{i,j}+R_{i,j}$ is the sum of the collisional and radiative rate coefficients. $P_{i,j}$ and $P_{j,i}$ represent the net upward and downward rates. $n_{i}$ and $n_{j}$ represent the population of the two levels. Slow ionization and recombination effects can appear.
They showed that the helium ionization balance has a significant effect on the energy balance and thermal structure in the chromosphere and transition region, as well as the opacity of the helium triplet, like He~\textsc{i} 10830~{\AA} and He~\textsc{i} D3 5876~{\AA}. To make progress calculating the He~\textsc{i} D3 5876~{\AA} line in this study from existing RADYN models, the so-called ``NE-NLTE'' method of \citet{2017A&A...597A.102G} is implemented using Lightweaver. This entails the development of a replacement statistical equilibrium function for the helium populations.\\

In Lightweaver, nonthermal collisional ionization rates and coronal XEUV irradiation are not included in the rate equation. Instead, their effects are incorporated indirectly through the non-equilibrium helium ion fractions obtained from RADYN. Following the NE-NLTE approach described and tested by \citet{2017A&A...597A.102G}, we use the RADYN thermodynamic snapshots and fix the helium ion fractions to their RADYN-derived non-equilibrium values. Lightweaver then solves the time-independent statistical-equilibrium equations for the level populations within each ionization stage, while keeping the ion fraction fixed. Thus, the method accounts for the combined effects of time-dependent ionization, nonthermal collisional ionization, and coronal XEUV irradiation as encoded in the RADYN ionization history, but does not explicitly calculate their individual contributions in Lightweaver.

\section{Results} \label{sec:floats}

\subsection{The modelling prediction} 
The atmospheric stratification obtained from the RADYN simulation was used as input to the Lightweaver code to compute the temporal evolution of the synthetic He~\textsc{i} D3 5876~{\AA} line profiles using the ``NE-NLTE'' method (Figure 5). The D3 multiplet consists of two main components, a blue component near 5875.5~{\AA} and a red component near 5875.9~{\AA}, together with several weaker fine-structure components. At the onset of electron-beam heating (approximately 1$-$3 s), the synthetic profile evolves from weak to increasingly strong absorption, with the absorption contrast reaching about 10$-$20$\%$. The absorption becomes strongest at $t\approx4 s$, accompanied by a blueshift of the line core, which may be attributed to chromospheric evaporation. At this stage, the absorption reaches a maximum contrast of approximately 49$\%$. At $t=5 s$, the profile transitions from absorption to emission. During this transition, emission first develops in the wings and subsequently fills in the central absorption, producing a central reversal. At later times, the profile evolves towards a broader emission profile. The detailed physical origin of this profile evolution is examined in Section 4.4.\\

\begin{figure*}[ht!]
\includegraphics[width=0.85\textwidth]{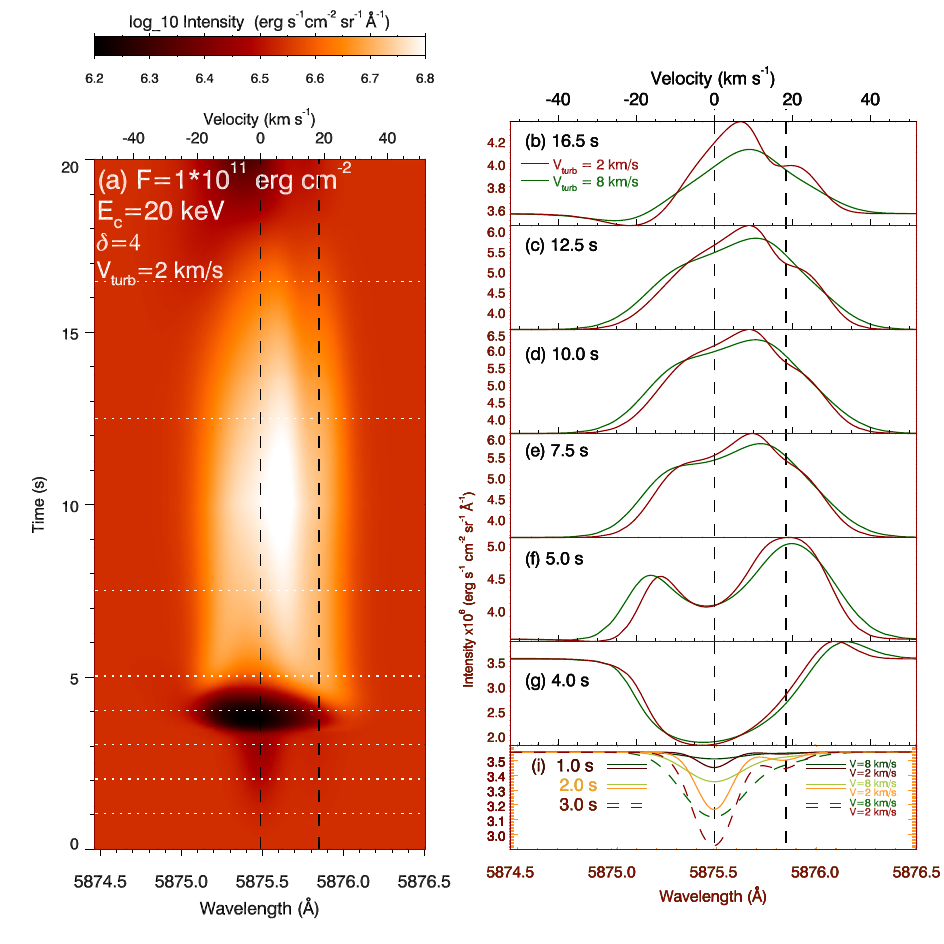}
\caption{The response of the He~\textsc{i} D3 5876~{\AA} line in a flare simulation (1F11E20D4). The vertical dashed lines indicate the two components of the wavelengths. The horizontal dotted lines indicate the times shown in panels (b-i). The abscissa axis is shown in both wavelengths and Doppler velocity.  We refer the Doppler velocity at the wavelength of 5875.5~{\AA} to be zero. The red and green curves indicate the line profiles calculated using the microturbulence velocity of 2 and 8 km $s^{-1}$, respectively.
\label{figure5}}
\end{figure*}

In addition, we investigate the effect of the microturbulent velocity on the line profile. Recent flare spectroscopy studies find that chromospheric non-thermal broadening can be substantially larger, typically reaching several to approximately 5$-$15 km$s^{-1}$ during flares. For example, \citet{10.3389/fspas.2023.1133429} inferred microturbulent velocities of about 5$-$15 km$s^{-1}$ from IRIS Mg~\textsc{ii} inversions, while \citet{2021A&A...649A.106Y} reported values of several km$s^{-1}$ up to about 5$-$10 km$s^{-1}$ from flare Ca~\textsc{ii} observations. To examine the sensitivity of our synthetic He~\textsc{i} D3 profiles to this parameter, we therefore repeated the calculations using a constant microturbulent velocity of 8 km$s^{-1}$. The result (Figure 5) shows that increasing the microturbulent velocity primarily leads to line width broadening and an decrease in the amplitude of the synthetic D3 profiles, while the overall spectral evolution transitions from absorption to emission. The occurrence of the predicted short-lived negative-flare phase remains qualitatively unchanged.

\subsection{The observed line profile of the He~\textsc{i} D3 5876~{\AA}
\label{subsec:general}}

As shown in Figure 6, the flare region is outlined by a black box (panel b), with an enlarged view presented in panel (c). Within the region of interest (ROI), the flare is accompanied by dynamic fibrils. The dark structures likely correspond to a minifilament or fibrils, which appear in absorption. During the flare peak, bright kernels and flare ribbons are visible. In the bright regions marked by the red and cyan boxes (boxes 1 and 2, respectively), the observed brightness may originate either from flare emission in He~\textsc{i} D3 5876~{\AA} line or from the underlying photospheric granulation. To distinguish between these possibilities, we focus on these boxed regions and select representative pixels (marked by blue asterisks) within the two subregions for further analysis of the temporal evolution of the spectral line profiles. \\

\begin{figure*}[ht!]
\includegraphics[width=0.98\textwidth]{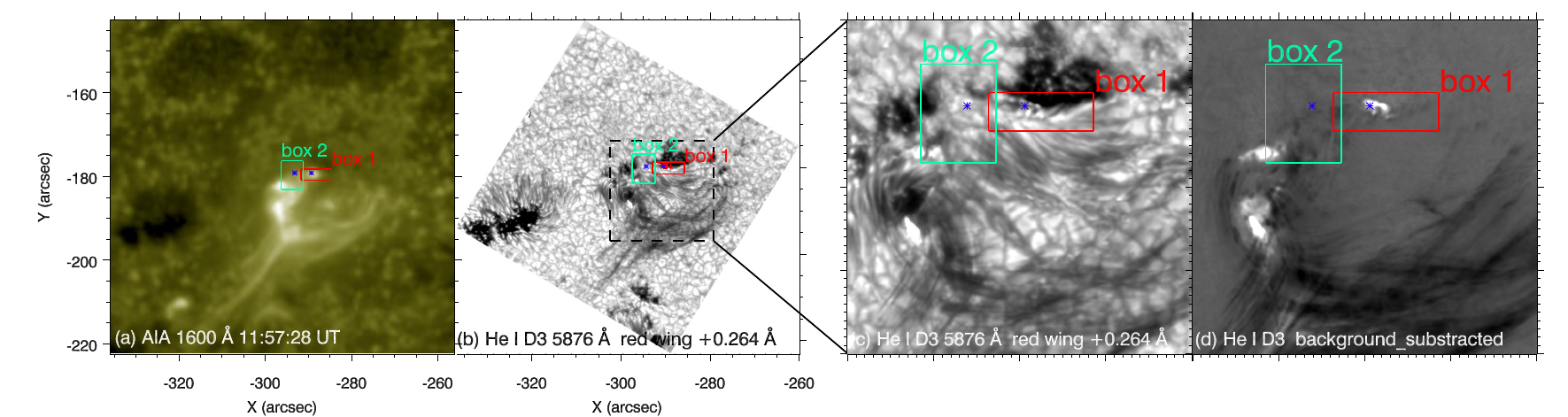}
\caption{Panels (a)$-$(b): near-simultaneous images of the sunspot and the flare emission are shown at 1600~{\AA} from SDO/AIA and He~\textsc{i} D3 5876~{\AA} at red wing 0.264~{\AA} from SST/CRISP; Panel (c): The zoomed-in image for the subregion indicated by the black box in panel (b); Panel (d): The He~\textsc{i} D3 5876~{\AA} red-wing image at +0.264~{\AA}, divided by a blue-wing image at $-0.660$~{\AA}. The two coloured regions indicated by the two boxes (box 1 in red colour and box 2 in cyan colour) are used to study their spectra. The red plus signs denote the locations (possible locations of the flare ribbon) where we studied the time evolution of the Stokes I parameters, and the two blue asterisks indicate the flaring region (in box 1) and non-flaring region (in box 2) in which the line profiles are plotted in Figure 7.
\label{figure6}}
\end{figure*}

To better isolate the chromospheric signal, we present the He~\textsc{i} D3 5876~{\AA} red-wing image at +0.264~{\AA}, with the background subtracted by dividing by the blue-wing image at $-0.660$~{\AA}, as shown in panel (d). This background-subtracted image enhances the contrast of both fibril darkening and flare brightening by effectively normalizing to the continuum intensity. As a result, the flare ribbon in box 1 appears as a clear brightening feature, while the selected location in box 2 exhibits absorption, indicating that the brightness seen in panels (b) \& (c) primarily originates from the photospheric granulation rather than flare emission. Based on the background-subtracted image in panel (d), the blue asterisk in box 1 represents the flare ribbon region, and the one in box 2 indicates a non-flaring region.\\

To investigate the temporal evolution of the spectral profiles during the SST observing period (11:57:23 UT to 12:01:03 UT), we plotted the He~\textsc{i} D3 5876~{\AA} line (the Stokes I parameter) at 16 wavelength positions for selected pixels in the two regions, as shown in Figure 7. These pixels are indicated by blue asterisks in boxes 1 (left panels) and 2 (right panels) in Figure 6. A clear difference is found between the two locations. In box 2, where granulation dominates, the line profiles exhibit absorption features. In contrast, in box 1, where the flare ribbon is located, the profiles exhibit emission with a Doppler redshift. No clear absorption is detected on the flare ribbon during the observing period.\\

\begin{figure*}[ht!]
\centering
\includegraphics[width=0.82\textwidth]{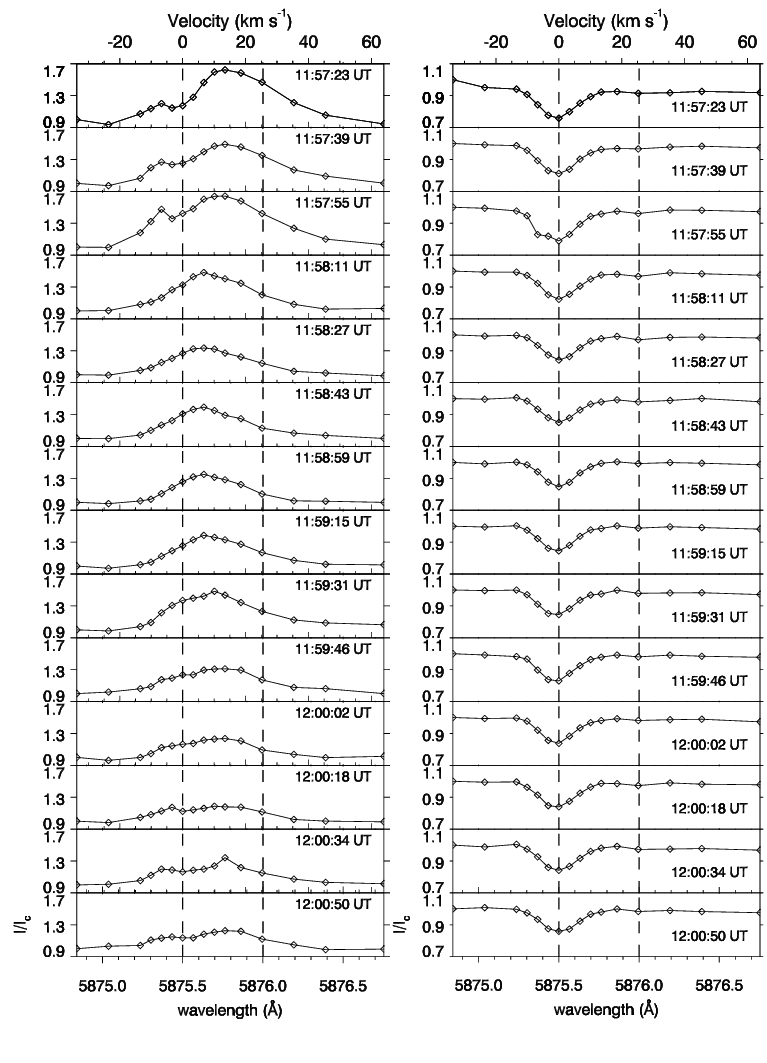}
\caption{Time evolution of the normalized Stokes I parameter of the He~\textsc{i} D3 5876~{\AA} profiles in two pixels (locations) indicated by two blue asterisks in Figure 6. The line profiles at the blue asterisk in box 1 (red, shown in Figure 6) are plotted in the left panels, and the line profiles at the blue asterisk in box 2 (cyan, shown in Figure 6) are plotted in the right panels. The diamonds correspond to the wavelength points $\lambda$ = [-0.660, -0.462, -0.264, -0.198, -0.132, -0.066, 0, 0.066, 0.132, 0.198, 0.264, 0.363, 0.495, 0.693, 0.891, 1.254]~{\AA} measured in the observation. 
\label{figure7}}
\end{figure*}

\subsection{Comparison of the observed profiles to the modelling prediction}
\label{subsec:general}

The CRISP D3 observations have a reported spectral resolution of R $\sim$ 110,000, corresponding to a transmission-profile FWHM of 0.052~{\AA} at 5876~{\AA} \citep{2019A&A...621A..35L}. We approximate the CRISP transmission profile by a Gaussian with this FWHM and then convolve it with the synthetic profiles. This is an approximation of the true profile \citep[see][]{2026A&A...711A..99D} and it is sufficiently accurate for the purpose of the present study. The resulting degraded synthetic profiles are used for comparison with the observed spectra in Figure 8.\\

\begin{figure}
\centering
\includegraphics[width=\columnwidth]{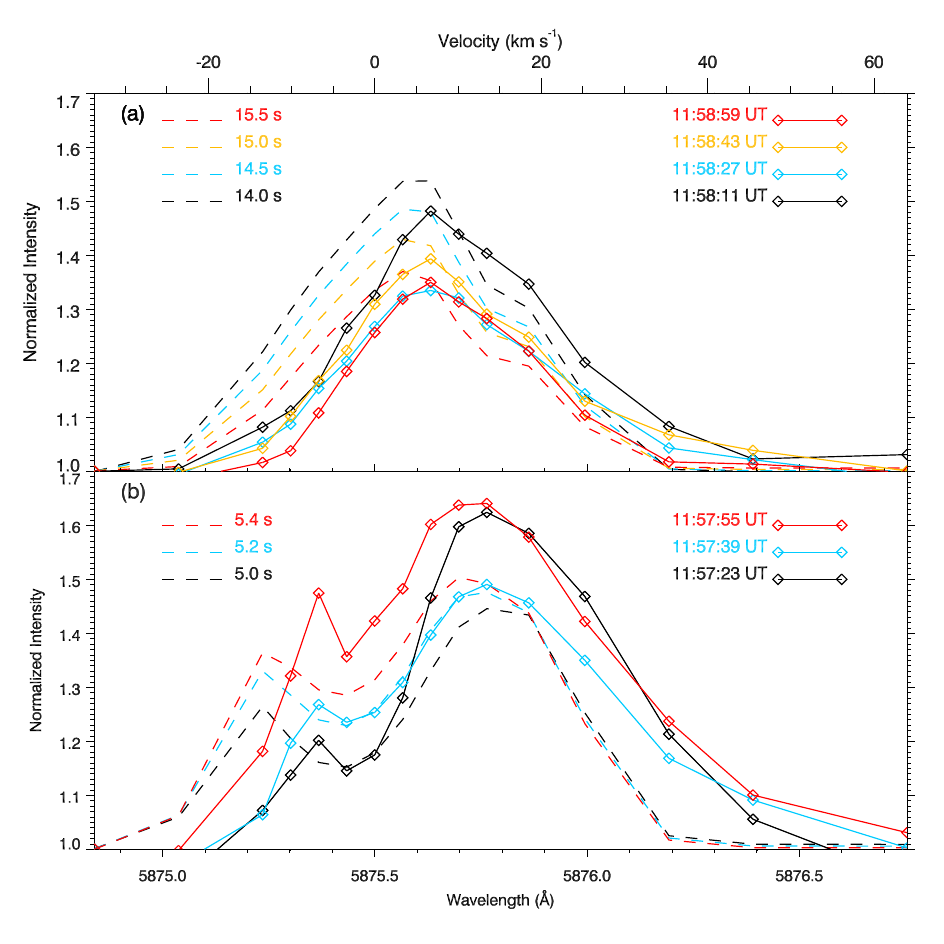}
\caption{Qualitative comparison of the observed (solid curves with diamonds) and degraded synthetic (dashed curves) line profiles of He~\textsc{i} D3 5876~{\AA} on the same scale on top of each other. Both profiles are normalized by dividing by the continuum intensity at 5874.84~{\AA}. Different colours represent different observing times of the observation and heating time in the modelling, respectively. The two vertical dashed lines indicate the two blue- and red-ward components of He~\textsc{i} D3 5876~{\AA} line.
\label{figure 8}}
\end{figure}

As shown in Figures 5 and 7, the short-lived negative-flare phase preceding the transition to emission is a model prediction and is not detected in the present observations. The predicted absorption contrast of 10$-$49$\%$ therefore represents a model prediction rather than an observationally reproduced feature. One possible explanation is that the observational cadence is insufficient to capture the absorption stage, which lasts only a few seconds. Alternatively, the absorption phase may have occurred prior to the start of the observations (11:57:28 UT). As shown in Figure 8, the subsequent evolution of the synthetic profiles qualitatively resembles the observed emission profiles, although the evolution occurs on a substantially shorter timescale in the simulation than in the observations. \\

The observations begin at 11:57:23 UT, by which time the line profile has already turned into emission, indicating that the initial absorption stage, if it happened, must have occurred prior to the start of the observations. Based on the similarity of the spectral morphology, the synthetic line profiles at heating times of 5.0$-$5.4 s show good agreement with the observed profiles during 11:57:23$-$11:57:55 UT. At this stage, the profiles exhibit emission with a central reversal, and the red component is stronger than the blue component. The line intensity increases with time. During 11:58:11$-$11:58:59 UT, the observed line profiles are consistent with the synthetic profiles at heating times of $\sim$14$-$15.5 s. In this phase, the line profiles display overall emission, with the blue component becoming stronger than the red component, while the line intensity gradually decreases over time. From the synthetic profiles, the line centres of both components are redshifted, corresponding to velocities of 1$-$5 km $s^{-1}$ inferred from the Doppler shift of the line core associated with the downflow. However, in the observations, the redshift is clearly seen in the blue component, while is less evident in the red component, which may be due to the limited spectral resolution of the scans.\\ 

Overall, the Doppler velocities of the two components appear to be comparable. Some discrepancies remain between the observed and the synthetic line profiles, including slight differences in line shape and intensity. These differences are likely caused by simplifying assumptions in the modelling, limitations of the radiative transfer calculations, and discrepancies between the adopted atomic model and the actual physical conditions in the solar atmosphere. An obvious discrepancy is that the observations show that the features persist for around 30$-$40 s in each case, whereas in the simulations the evolution is much faster. The difference is likely related to assumptions about the heating duration and energy flux in the simulations. Variation in heating strength and temporal evolution can significantly affect ribbon dynamics and emission properties proposed by \citet{2024ApJ...970...21K}. More realistic heating scenarios should be explored in future modelling efforts.\\

\subsection{Line formation of He~\textsc{i} D3 5876~{\AA} in this C3.6 flare
\label{subsec:general}}

To investigate the evolution of the line profile and its formation mechanism, we analysed the contribution function and its components at 3, 4, 5, and 12.5 seconds, in Figures 9$-$10. Following the approach of \citet{1997ApJ...481..500C}, we examined the contribution function to the emergent intensity (C$_{I}$), defined through 

\begin{equation}
I{_\nu} = \int_{z_0}^{z_1} S{_\nu}\tau{_\nu}e{^{-\tau_\nu}} \frac{\chi{_\nu}}{\tau{_\nu}}dz,
\end{equation}

where the contribution function can be written as 

\begin{equation}
C{_\nu} =  S{_\nu}\tau{_\nu}e{^{-\tau_\nu}} \frac{\chi{_\nu}}{\tau{_\nu}}.
\end{equation}
\begin{figure*}[ht!]

\includegraphics[width=1.00\columnwidth]{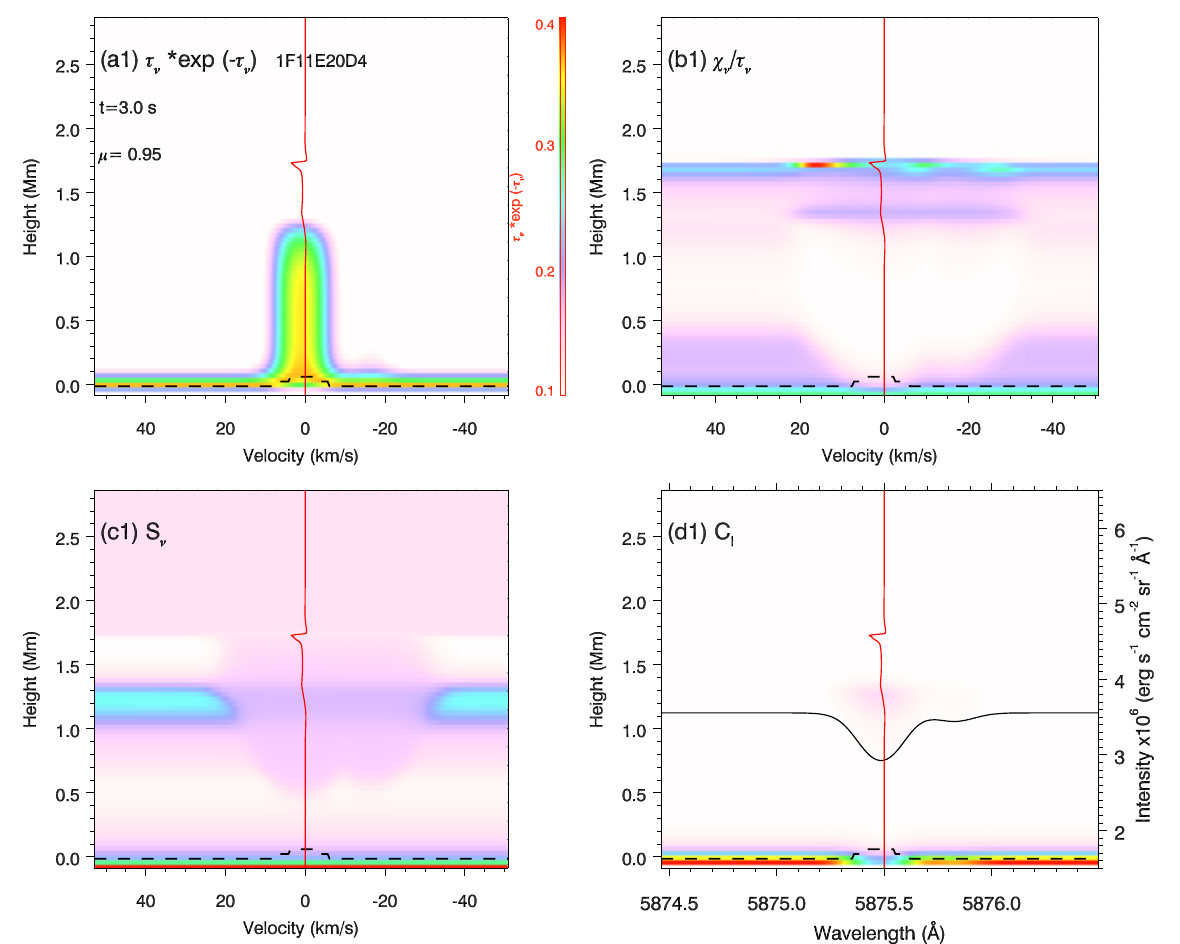}
\includegraphics[width=1.00\columnwidth]{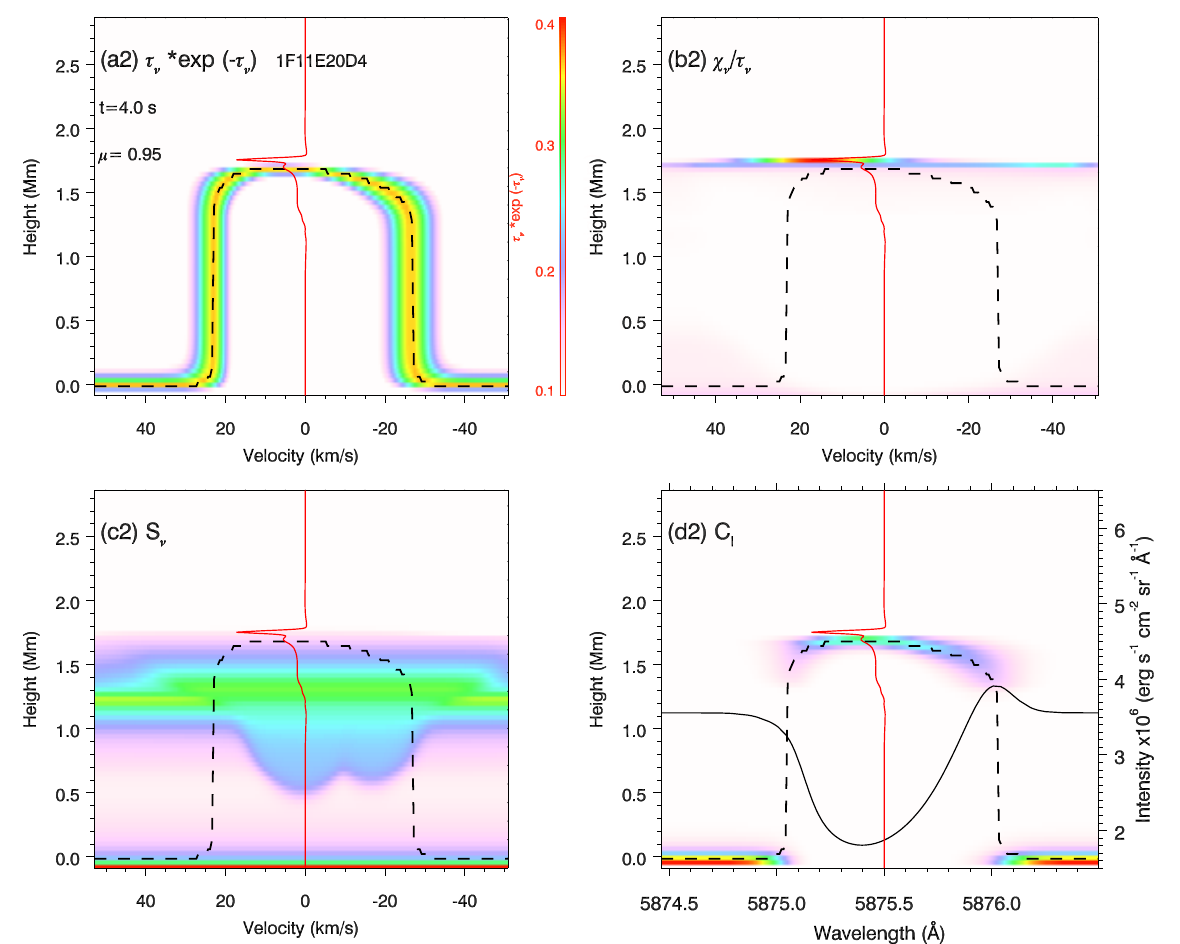}
\caption{Contribution function for He~\textsc{i} D3 5876 \AA\ at heating time of t = 3 s (left four panels) and 4 s (right four panels) during the 1F11E20D4 simulation. Each subfigure images a separate constituent of the overall contribution function, which is stated in the lower right section of each panel. The red line shows the atmospheric macroscopic velocity, and the height at $\tau_{\nu}$ = 1 surface is indicated by the black dashed curve. The emergent line intensity is overplotted on the lower right panels in a black curve.}
\label{figure9}
\end{figure*}

\begin{figure*}[ht!]

\includegraphics[width=1.00\columnwidth]{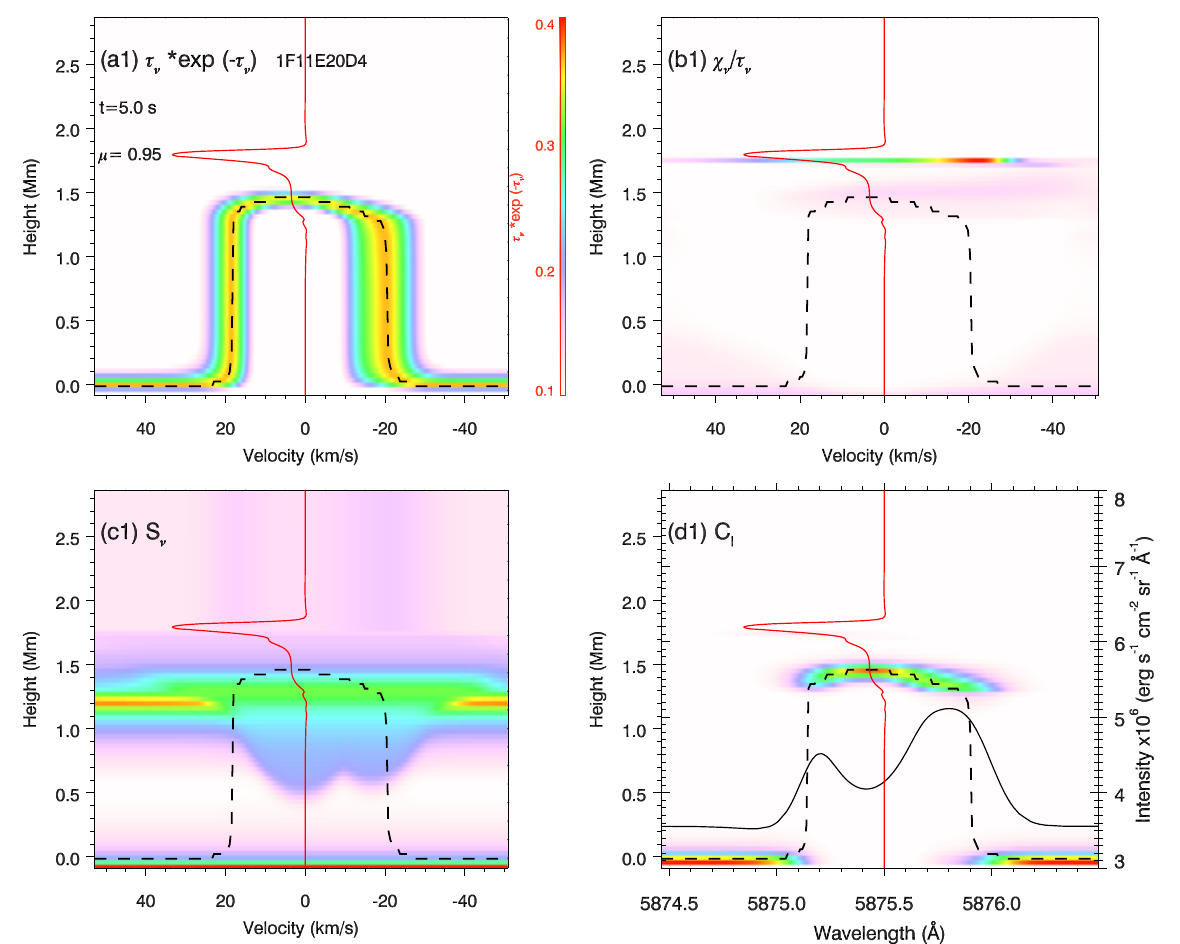}
\includegraphics[width=1.00\columnwidth]{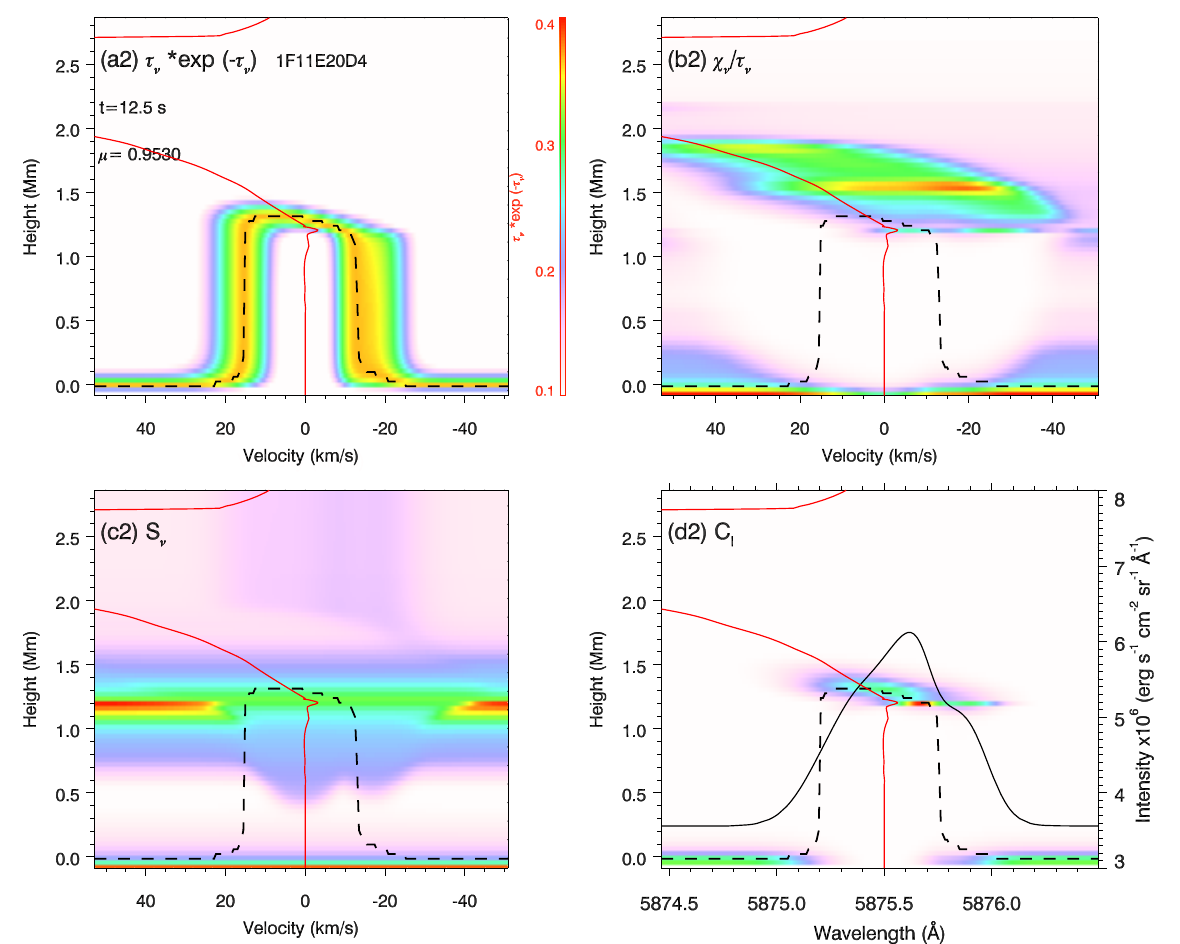}
\caption{Contribution functions for He~\textsc{i} D3 5876 \AA\ at heating time of t = 5 s (left four panels) and 12.5 s (right four panels) during the 1F11E20D4 simulation. Each subfigure images a separate constituent of the overall contribution function, which is stated in the lower right section of each panel. The red line shows the atmospheric macroscopic velocity, and the height at $\tau_{\nu}$ = 1 surface is indicated by the black dashed curve. The emergent line intensity is overplotted on the lower right panels in a black curve.
\label{figure10}}
\end{figure*}

Accordingly, the contribution function can be decomposed into three terms. In Figures 9$-$10, the upper left panels show the term of $\tau{_\nu}e{^{-\tau_\nu}}$, which peaks sharply at $\tau_{\nu}$ = 1. The upper right panels display the term $\chi{_\nu}/\tau{_\nu}$, which highlights regions with a high density of absorbing particles at low optical depth. This term is determined by the velocity gradient and affects the asymmetry of the line profile. The lower left panels show the total source function $S{_\nu}{^{tot}}$,

\begin{equation}
S{_\nu}{^{tot}} =  \frac{ \displaystyle \sum_{i=1}^{6} j{_\nu}{^{l_i}}+j{_\nu}{^c}}{\displaystyle \sum_{i=1}^{6}  \chi{_\nu}{^{l_i}}+\chi{_\nu}{^c}}.
\end{equation}

where $\displaystyle \sum_{i=1}^{6} j{_\nu}{^{l_i}}$ and $\displaystyle \sum_{i=1}^{6}  \chi{_\nu}{^{l_i}}$ indicate a sum of the emissivity and the opacity over the six overlapping transitions. So, the $S{_\nu}{^{tot}}$ is a sum over the six transitions and the continuum source function. The lower right panels show the resulting contribution function $C{_\nu}$, i.e., the product of the above three panels. In these diagrams, macroscopic velocities are overplotted as red curves (positive values indicate upflows), the emergent intensity is shown by black curves, and the $\tau_{\nu}$ = 1 surface is indicated by dashed lines.\\

As is well known, the He~\textsc{i} D3 5876~{\AA} line originates from transitions between the 1s2p $^3P_{2,1,0}$ and 1s3d $^3D_{3,2,1}$ levels of the helium triplet system. The corresponding term diagram is shown in Figure 11. Consequently, the He~\textsc{i} D3 5876~{\AA} line is composed of six fine-structure components located at 5875.545, 5875.561, 5875.562, 5875.571, 5875.588, and 5875.913~{\AA}, arising from the splitting of the total angular momentum quantum number J. 
The values of the total source function at each of the six transition components are listed in Table 1.
The source functions of the five blueward components are nearly identical, whereas that of the redward component differs significantly from the others. As a result, the observed line profiles can be effectively represented by two distinct components. The source function defined in Equation (4) and used throughout this paper corresponds to the total source function (Table 1), which includes all six components and the continuum, evaluated at the wavelengths of the individual components.\\

\begin{figure}[ht!]
\centering
\includegraphics[width=\columnwidth]{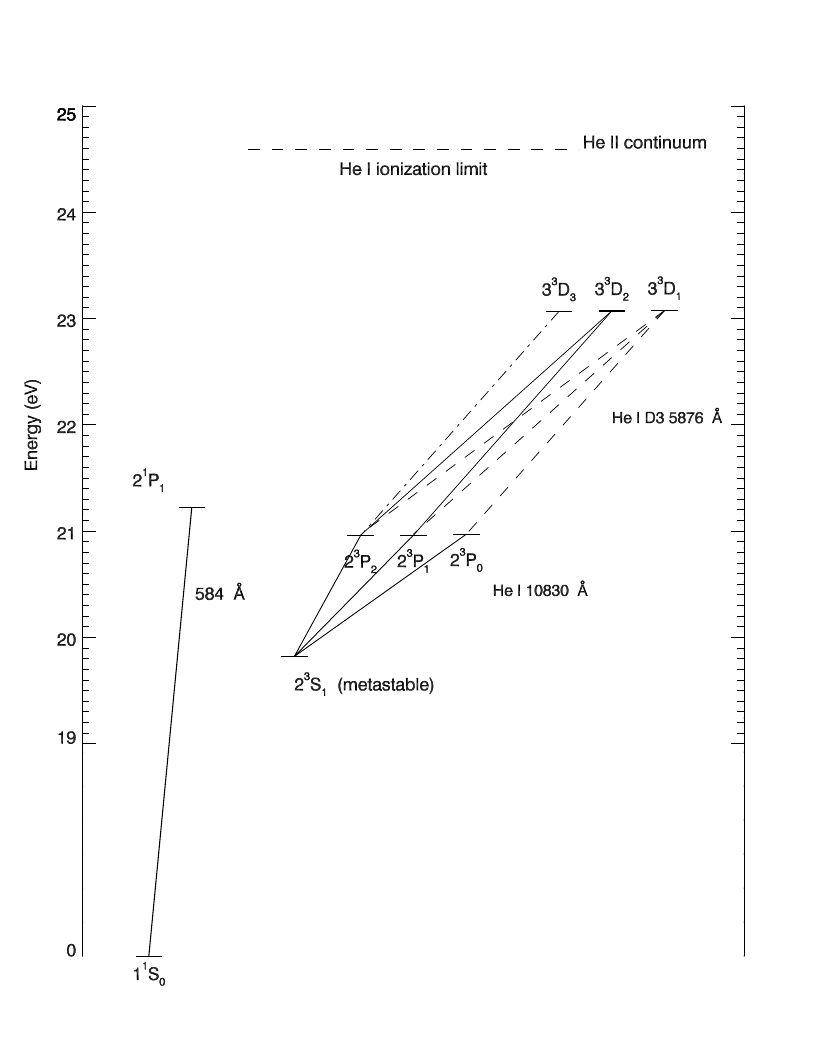}
\caption{The term diagram of Helium singlet and triplet. The He ~\textsc{i} 10830 \AA\ and He ~\textsc{i} D3 5876 \AA\ are formed between metastable $^3$S$_{1}$ and $^3$P$_{2,1,0}$, and $^3$P$_{2,1,0}$ and $^3$D$_{3,2,1}$, respectively. The six transitions indicated by six lines (lines, dashed lines, and dotted-dashed line) between $^3$P$_{2,1,0}$ and $^3$D$_{3,2,1}$ are the six components of He ~\textsc{i} D3 5876 \AA\ line.
\label{figure11}}
\end{figure}

The formation heights of the two components are located in regions characterized by downflows with velocities of less than 5 km$s^{-1}$, which supports the Doppler velocity estimates presented above. We find that there is a slight difference in the formation heights of the two components, leading to different local downflow velocities. Consequently, the Doppler shifts of the two components exhibit small but noticeable differences. On the other hand, the line profiles are influenced not only by Doppler shift but also by variations in the source function. In particular, the maximum intensity of the line profile corresponds to the maximum of the source function, as demonstrated in Figure 12 (c1$-$c2), rather than to the maximum Doppler velocity. This effect may lead to an overestimation of the Doppler velocity if it is inferred solely from the line profile. Therefore, the derived Doppler shifts should be interpreted with caution.\\

\begin{figure*}[ht!]
\includegraphics[width=0.98\textwidth]{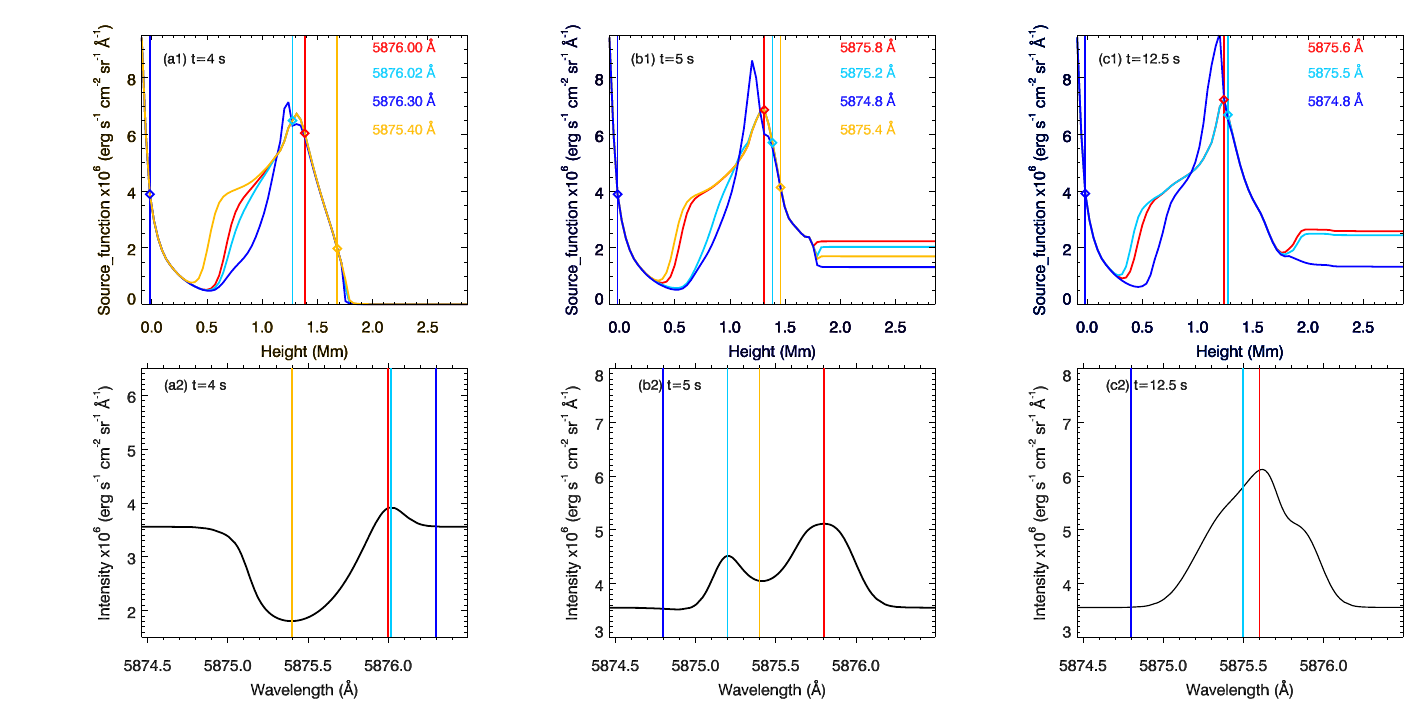}
\caption{The source function with height (a1$-$c1) and the line intensity with wavelength (a2$-$c2) of the He~\textsc{i} D3 5876 \AA\ line at 4, 5 and 12.5 s. The colourful vertical lines indicate the wavelength points of interest in panels (a2$-$c2). The colourful vertical lines in panels (a1$-$c1) show the height at $\tau =1$, and the colourful diamond signs indicate the source function at $\tau =1$ height at each wavelength point of interest.
\label{figure12}}
\end{figure*}

\begin{table}[htbp]
\centering
\caption{The values of the height ($\tau$=1) and total source function at each of the six transition components of He~\textsc{i} D3 5876~{\AA} line}
\begin{tabular}{p{0.6cm}p{2cm}p{1.5cm}p{2cm}}
\hline
     t=4 s &Wavelength ({\AA})&Height ($\tau$=1) (Mm) &Source function $\times 10^{6}$ ($ergs^{-1}cm^{-2}{\mathrm{sr}}^{-1}${\AA}$^{-1}$) \\
     \hline
     &5875.545&1.68132&1.96776\\
     &5875.561&1.68132&1.96775\\
     &5875.562&1.68132&1.96775\\
     &5875.571&1.68132&1.96775\\
     &5875.588&1.68132&1.96774\\
     &5875.913&1.53378&3.86777\\
     \hline
      t=5 s &Wavelength ({\AA})&Height ($\tau$=1) (Mm)  &Source function $\times 10^{6}$ ($ergs^{-1}cm^{-2}{\mathrm{sr}}^{-1}${\AA}$^{-1}$) \\
     \hline
     &5875.545&1.42312&4.92937\\
     &5875.561&1.42312&4.92936\\
     &5875.562&1.42312&4.92936\\
     &5875.571&1.42312&4.92936\\
     &5875.588&1.42312&4.92934\\
     &5875.913&0.205852&1.22923\\ 
     \hline
      t=12.5 s &Wavelength ({\AA})&Height ($\tau$=1) (Mm)  &Source function $\times 10^{6}$ ($ergs^{-1}cm^{-2}{\mathrm{sr}}^{-1}${\AA}$^{-1}$) \\
     \hline
     &5875.545&1.27557&6.68798\\
     &5875.561&1.27557&6.68798\\
     &5875.562&1.27557&6.68798\\
     &5875.571&1.27557&6.68797\\
     &5875.588&1.23868&7.22271\\
     &5875.913&0.0214175&2.98031\\
     \hline

\end{tabular}

\end{table}

Figure 9 shows the line formation at $t = 3 s$ (left four panels) and $t = 4 s$ (right four panels), corresponding to the early stage of heating. At $t=3 s$, the $\tau_\nu = 1$ height is located at approximately $0-0.1$ Mm. The contribution function in the line core reaches its maximum in the photosphere, with a secondary peak at heights of 1.1$-$1.4 Mm, indicating a minor chromospheric contribution. The resulting line profile exhibits weak absorption. At this stage, the macroscopic velocity is small, with chromospheric evaporation producing upflows of less than 5 km $s^{-1}$. The chromospheric contribution to the line, formed at 1.1$-$1.4 Mm, remains weak, and the velocity gradient is insufficient to significantly modify the $\chi{_\nu}/\tau{_\nu}$ term. As a result, the line profile remains symmetric. In contrast, the contribution function of the line core near $0-0.1$ Mm is dominant, and the relatively large source function in the photosphere leads to the emergent intensity being primarily determined by the continuum, with only weak chromospheric absorption near the line core. This explains why He~\textsc{i} D3 images show bright photospheric granulation and why chromospheric structures are difficult to detect under quiet-Sun or weak-activity conditions. Under the assumption of complete redistribution (CRD), the line source function is independent of frequency. However, the total source function includes a contribution from the continuum and therefore becomes frequency dependent, which affects the emergent intensity. As a result, the continuum contribution plays a significant role in the formation of the observed line.\\

As the heating continues ($t=4s$), the temperature increases and the line profile broadens, as shown in Figures 4 and 9. The $\tau_\nu =1$ height in the line core rises to approximately 1.7 Mm, where the contribution function reaches its maximum. The line becomes optically thick and is formed within a narrow layer between 1.6 and 1.8 Mm. In this particular RADYN atmosphere, the dominated contribution to the emergent D3 intensity originates from plasma with temperature of approximately 2.5$-$3.5 $\times$ $10{^4}$ K, which is narrower than the temperature range of 2 $\times$ 10${^4}$$-$2 $\times$ $10{^5}$ K reported for Ellerman bombs/UV burst \citep{2021A&A...652A.146L}. The upflow velocity increases, reaching a maximum of about 20 km $s^{-1}$, while the velocity in the line formation region is approximately 5 km $s^{-1}$, leading to a blueshift of the line core. The $\chi_{\nu}$/$\tau_{\nu}$ term reflects the effect of the velocity gradient on line asymmetry. Since the velocity just above the $\tau_{\nu}=1$ height is slightly positive (with upward velocity defined as positive), higher lying atoms absorb at redder wavelengths, so the opacity higher up is smaller on the blue side, causing a blue-wing asymmetry of the line. Compared to earlier times, the line shows significantly enhanced absorption at the line core, with a contrast reaching approximately 49\%. We suggest that this could be due to the He~\textsc{i} D3 triplet being repopulated across a wider range of heights, widening the emitting region in the wings. As a result, emissions from the near-wing originate from higher layers, increasing both the line width and intensity.
Test calculations without the non-equilibrium ionization treatments show substantially weaker absorption during the early heating stage, as shown in Figure 13. This comparison demonstrates that the NE-NLTE treatment incorporating the non-equilibrium ionization inherited from RADYN plays an important role in enhancing the early-stage He~\textsc{i} D3 absorption. Since the NE-NLTE treatment results from the combined effects of time dependent evolution, nonthermal collisional ionization, and coronal EUV irradiation. \\

\begin{figure*}[ht!]
\includegraphics[width=0.98\textwidth]{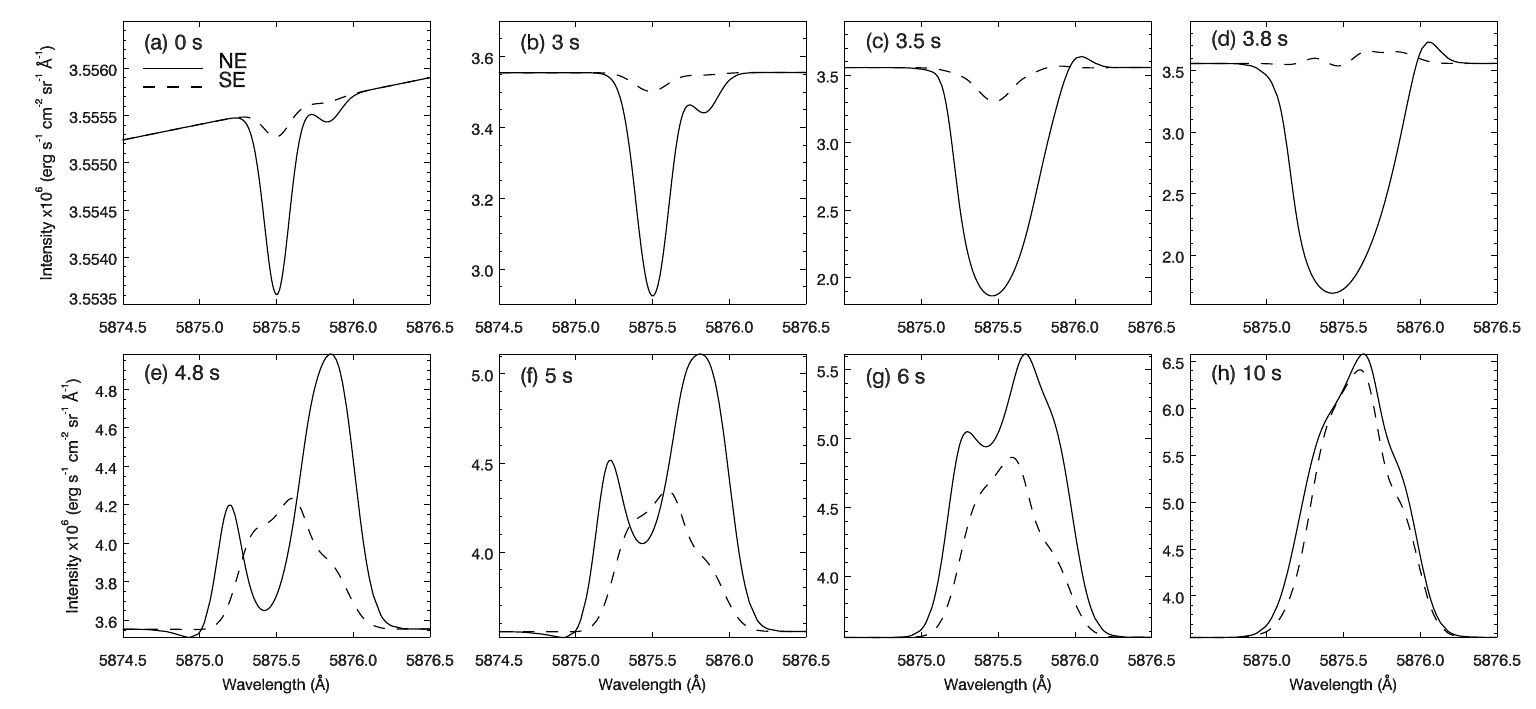}
\caption{Comparison of the synthetic He~\textsc{i} D3 5876~{\AA} line profiles calculated using the NE-NLTE method (solid lines) and the
statistical-equilibrium calculation (dashed lines) without the NE-LTE treatment at heating times of 0, 3, 3.5, 3.8, 4.8, 5, 6, and 10 s.
\label{figure 13}}
\end{figure*}

On the other hand, the line wing around 5876~{\AA} transitions from absorption to emission earlier than the line core. Figure 12 shows the source function at selected wavelengths for times of 4, 5, and 12.5 s. According to the Eddington-Barbier relation, the emergent intensity can be approximated by the source function at $\tau_\nu=1$. We find that the source function in the line wings (5876.00 and 5876.02~{\AA}) exceeds that of the continuum (5876.3~{\AA}), while the source function at the line core (5875.40~{\AA}) is the lowest at $t = 4 s$. This behaviour is consistent with the synthetic line profile (Figure 10(a1) and (a2)), explaining why the wing transitions to emission earlier than the line core. \\

Figure 10 shows the line formation at $t=5 s$ (left four panels) and $t = 12.5 s$ (right four panels). At around $t=5 s$, the line transitions from absorption to emission and exhibits a central reversal, consistent with the observed line profiles during 11:57:23 UT$-$11:57:55 UT (Figure 6). The central reversal arises from the structure of the source function (Figure 12(b1) and (b2)). Specifically, the source function at the line core (5875.4~{\AA}) has a local minimum, approaching the value of the continuum source function, while the source functions in the line wings (at 5875.2 and 5875.8~{\AA}) are higher. This results in stronger emission in the wings compared to the line core. Furthermore, the source function at 5875.8~{\AA} exceeds that at 5875.2~{\AA}, leading to stronger emission at 5875.8 ~{\AA}. As shown in Figure 10(d1), the line is formed at heights of 1.3$-$1.5 Mm, where the upflow velocity is about 4 km $s^{-1}$, and the velocity gradient is relatively small. Consequently, the line exhibits only a slight blueshift. At this stage, the $\tau_\nu=1$ height moves downward from about 1.7 Mm to 1.4 Mm, where the dominant contribution to the He~\textsc{i} D3 radiation comes from plasma with temperatures of approximately 2.5$-$3.5$\times$10$^{4}$ K.\\

After $\gtrsim 7.5 s$, the line profile evolves into full emission, consistent with the observed profiles after 11:58:11 UT (Figure 7, left panel and Figure 8). Figure 10 (right four panels) shows the line formation at $t = 12.5 s$. At this stage, the line is entirely in emission. A weak downflow of 1$-$3 km$s^{-1}$ at the line formation height (around 1.2 Mm) shifts the line core slightly towards the red side. Moreover, the downflow velocity decreases towards deeper layers. As a result, higher lying atoms absorb at bluer wavelengths, making the opacity higher up is smaller on the red side of the line, and the $\chi_{\nu}$/$\tau_{\nu}$ term is larger redward of the velocity. Thus, the line profile presents red asymmetry. In addition, the source function at 5875.6~{\AA} is higher than that at 5875.5~{\AA}, further strengthening the red-wing emission. As time progresses, the downflow propagates into deeper layers with decreasing velocity, which likely accounts for the gradual reduction of the Doppler redshift. However, as noted above, deriving Doppler velocities solely from the line profiles may lead to overestimation. This is because the peak intensity of the line profile is primarily determined by the maximum of the source function, while the overall line shape results from the combined effects of velocity, opacity, and source function variations.
 \\

\section{Discussion and conclusions} \label{sec:cite}
In this paper, we investigated a C3.6-class flare using high-quality, high-resolution spectropolarimetric observations of the He~\textsc{i} D3 5876~{\AA} line obtained with SST/CRISP on May 5, 2015. These observations were complemented by EUV/UV observations from AIA and photospheric continuum and magnetogram data from HMI on board SDO. Hard X-ray observations were obtained from Fermi, and the nonthermal electron parameters were obtained by performing Fermi hard X-ray spectral fitting. \\

We compared two sets of He~\textsc{i} D3 5876~{\AA} line profiles from distinct bright regions: One in bright granulation and the other on the flare ribbon, corresponding to the footpoint of the flare loop. The spectral profiles and their temporal evolution show clear differences. The granulation region exhibits persistent absorption with little temporal variation, while the line profile in the flare ribbon evolves significantly over time, showing emission with central reversal and then the overall emission.\\

Using the Lightweaver framework with a modified population update function and taking snapshots from an F-CHROMA RADYN simulation with electron beam parameters closely matched to those derived from Fermi, we calculated the He~\textsc{i} D3 5876~{\AA} line for this C3.6 flare and compared the synthetic profiles with SST observations. In the Lightweaver code, the ``NE-NLTE'' method of \citet{2017A&A...597A.102G} is implemented, and it adopts the non-equilibrium helium ion fractions from RADYN. These ion fractions retain the effects of the time-dependent ionization history produced by the RADYN simulation, including the effects of non-thermal collisional processes and coronal photoionization. As a result, the modelled line profiles are expected to exhibit a more realistic temporal evolution, particularly during the early heating stage, compared to calculations assuming statistical equilibrium and thermal collisional rates. The comparison between the two methods is presented in Figure 13. \\

The He~\textsc{i} D3 5876~{\AA} line demonstrates good diagnostic capability for solar flares. The synthetic line profiles show enhanced absorption during the initial heating phase, followed by a transition to emission. The observed redshifts are associated with the downward motion possibly caused by chromospheric condensation. Notably, the enhanced absorption phase is short-lived, occurring only during the early stage of heating, with a contrast ranging from 10$\%$ to 49$\%$. This result highlights He~\textsc{i} D3 5876~{\AA} line to the combined non-equilibrium treatment, which incorporates the effects of nonthermal energy deposition, coronal XEUV irradiation, and time-dependent ionization through the helium ionization fractions obtained from RADYN. \\

We further analysed the line formation using the contribution function following the approach of \citet{1997ApJ...481..500C}. 
In the flare atmosphere considered here, the He~\textsc{i} D3 5876~{\AA} line is formed within a relatively thin layer at heights of $1.2-1.8$ Mm, with the dominant contribution to the emergent radiation originating from plasma with temperatures of approximately 2.5$-$3.5$\times$10$^ {4}$ K.
During the initial absorption stage, the line is optically thin and dominated by the continuum source function. The contribution function is therefore stronger in the photosphere than in the chromosphere, leading to weak absorption features. As heating continues, the temperature expands upward, and the line formation height increases. The upflow resulting from the chromospheric evaporation leads to the blueshift of the line core, and the velocity gradient (velocity increases inward) results in a blue asymmetry of the line profile during the early heating phase. Subsequently, the line turns into emission, with the line wings turning first due to a higher source function than the line core. Meanwhile the line core exhibits a central reversal due to the local minimum in the source function. Finally, the line profile evolves into overall emission and should show a Doppler redshift of less than 5 km $s^{-1}$, determined by the downflow related to the chromospheric condensation. Furthermore, the velocity gradient (velocity decreases deeper in the atmosphere) causes the red asymmetry of the line profile. In addition, the large source function leads to a strong emission and the maximum of the line intensity. \\

Our results are consistent with previous studies which report the dimming of He~\textsc{i} 10830~{\AA} during solar flares \citep[e.g.][]{2021ApJ...912..153K}. \citet{2021ApJ...912..153K} demonstrated that nonthermal collisional ionization can contribute significantly to the dimming of He~\textsc{i} 10830~{\AA} during solar flares, making this line a potential diagnostic of electron-beam energy deposition. Recent radiation hydrodynamic simulations by \citet{2024ApJ...970...21K} further showed that flare-ribbon front can be associated with the early response of the atmosphere to electron-beam heating. In their simulations, nonthermal collisional processes contribute substantially to the initial atmospheric response, producing a dark ribbon front before the transition to a bright ribbon as thermal heating becomes increasingly important. These result provide a useful context for interpreting the transient absorption predicted in our He~\textsc{i} D3 5876~{\AA} calculations, although the individual contributions of nonthermal ioniziation and coronal EUV irradiation are not isolated in our present calculations. A natural next step is to perform a series of controlled calculations that separately assess the contributions of nonthermal collisional ionization and coronal EUV photoionization to the He~\textsc{i} D3 5876~{\AA} response. Such calculations would allow us to disentangle the individual roles of these processes and to further assess the diagnostic potential of D3 for probing electron-beam energy deposition and radiative effects during solar flares.\\

Moreover, the lifetime of ribbon fronts has been shown to reflect the duration of low-flux, high-energy electron precipitation that precedes more intense energy deposition.
The He~\textsc{i} D3 5876~{\AA} and He~\textsc{i} 10830~{\AA} lines, both originate from the helium triplet system and share the level 2$^3P_{2,1,0}$. Therefore, they are expected to respond in a similar manner to nonthermal and radiative processes. Results derived for He~\textsc{i} 10830~{\AA} are thus likely applicable to the D3 line as well, although a dedicated quantitative comparison remains necessary. In our observations, no clear dark ribbon front is detected; however, the synthetic He~\textsc{i} D3 5876~{\AA} profiles exhibit an early absorption phase during the initial heating stage. Future work is needed to systematically explore how the lifetime and morphology of ribbon fronts are controlled by electron-beam parameters, in particular the energy flux and spectral distribution.\\

In summary, high-resolution observations of the He I D3 5876 Å line reveal fine-scale structures that are difficult to resolve in previous observations, including dark fibrils and weak flares. The NE-NLTE treatment implemented in Lightweaver provides a framework for synthesizing helium triplet lines under flare conditions by incorporating the non-equilibrium helium ionization fractions obtained from RADYN. Compared with statistical-equilibrium calculations, the NE-NLTE approach produces substantially stronger absorption during the early stage of electron-beam heating, followed by the transition to emission. These results highlight the importance of accounting for non-equilibrium helium ionization when modelling the temporal evolution of He I D3 during flares and provide a basis for future investigations of helium triplet lines as diagnostics of energy deposition in the solar chromosphere.\\

\begin{acknowledgements}
This work is supported by the Strategic Priority Research Program of the Chinese Academy of Sciences, grant No. XDB 0560000 (XDB0560102). This work is also supported by China's Space Origins Exploration Program (GJ11020405, GJ11020408), the National Key R\&D Program of China 2021YFA1600502 (2021YFA1600500), and NSFC grants 12527802, 12273101, 12403068, 12173092, 12273115, and 12073081. The work is also supported by the Youth Fund of JiangSu No. BK20241707. LF was supported by grants ST/T000422/1 and ST/X000990/1 made by the UK Research and Innovation's Science and Technology Facilities Council. C.M.O is grateful to the Royal Astronomical Society's Norman Lockyer Fellowship, and the University of Glasgow's Lord kelvin/Adam Smith Leadership Fellowship for financially supporting this work. The authors are grateful to the F-CHROMA project for the availability of a grid of RADYN simulations. The research leading to these results has received funding from the European Community's Seventh Framework Programme (FP7/2007-2013) under grant agreement no. 60682 (F-CHROMA), and from the Research Council of Norway through the Programme for Supercomputing. The Institute for Solar Physics is supported by a grant for research infrastructures of national importance from the Swedish Research Council (registration number 2021-00169). The Swedish 1-m Solar Telescope is operated on the island of La Palma by the Institute for Solar Physics of Stockholm University in the Spanish Observatorio del Roque de los Muchachos of the Instituto de Astrof\'isica de Canarias. This project has been funded by the European Union through the European Research Council (ERC) under the Horizon Europe program (MAGHEAT, grant agreement 101088184). 
 
\end{acknowledgements}

\end{document}